\documentclass[acmsmall,nonacm]{acmart}

\AtBeginDocument{%
  }

\usepackage{color}
\usepackage{euscript}
\usepackage{graphicx}
\usepackage{mathrsfs}
\usepackage{microtype}
\usepackage[normalem]{ulem}
\usepackage{wrapfig}

\def\extraspacing{\vspace{2mm} \noindent}

\newtheorem{theorem}{Theorem}
\newtheorem{lemma}[theorem]{Lemma}

\newtheorem{definition}{Definition}

\newcommand{\myitems}[1]{\begin{itemize}#1\end{itemize}}

\newcommand{\myeqn}[1]{\begin{eqnarray}#1\end{eqnarray}}

\newcommand{\set}[1]{\{#1\}}

\def\-{\mbox{-}}

\def\real{\mathbb{R}}

\def\nn{\nonumber}

\def\*{\star}

\newcommand{\codelink}{\url{https://github.com/astarmf601712306/IOAS}}

\usepackage{verbatim}
\usepackage{subcaption}
\usepackage{url}
\usepackage{booktabs}
\usepackage{siunitx}
\usepackage{amsmath}
\usepackage{diagbox}
\usepackage{multirow}
\usepackage[ruled,vlined]{algorithm2e}
\usepackage{algpseudocode}
\usepackage{comment}
\usepackage{environ}
\usepackage{xcolor}
\usepackage{listings}
\usepackage{stfloats}
\usepackage{enumitem}
\usepackage{tikz}

\lstdefinestyle{textstyle}{
    basicstyle=\ttfamily\small,
    numbers=none,
    frame=single,
    breaklines=true,
    showstringspaces=false
}

\newenvironment{description*}%
  {\vspace{-1ex}\begin{description}%
    \setlength{\itemsep}{-0.5ex}%
    \setlength{\parsep}{0pt}}%
  {\end{description}}
\renewcommand{\myitems}[1]{%
  \begin{itemize}[
    leftmargin=*,
    topsep=1pt,
    itemsep=0pt,
    parsep=0pt,
    partopsep=0pt
  ]
    #1
  \end{itemize}%
}

\newenvironment{enumerate*}%
  {\vspace{-1ex}\begin{enumerate}%
    \setlength{\itemsep}{-0.5ex}%
    \setlength{\parsep}{0pt}}%
  {\end{enumerate}}

\renewcommand{\S}{\mathcal{S}}
\newcommand{\T}{\mathcal{T}}
\newcommand{\I}{\mathcal{I}}
\newcommand{\Ov}{\text{Ovl}}

\newcommand{\subtree}{\text{subtree}}

\def\extraspacing{\vspace{1mm} \noindent}

\title[Independent Overlap-Aware Sampling on Interval Data]{Independent Overlap-Aware Sampling on Interval Data}
\titlenote{This is the full version of the paper that appears in \emph{Proceedings of the ACM on Management of Data}, Vol.~5, No.~1 (SIGMOD), Article~33, February 2027.}
\author{Kaijie Zhang}
\email{kzhangcj@connect.hkust-gz.edu.cn}
\affiliation{%
  \institution{The Hong Kong University of Science and Technology (Guangzhou)}
  \city{Guangzhou}
  \state{Guangdong}
  \country{China}
}

\author{Junhao Gan}
\email{junhao.gan@unimelb.edu.au}
\affiliation{%
  \institution{The University of Melbourne}
  \city{Melbourne}
  \state{Victoria}
  \country{Australia}
}

\author{Shangqi Lu}
\authornote{Corresponding author.}
\email{shangqilu@hkust-gz.edu.cn}
\affiliation{%
  \institution{The Hong Kong University of Science and Technology (Guangzhou)}
  \city{Guangzhou}
  \state{Guangdong}
  \country{China}
}

\renewcommand{\shortauthors}{Zhang et al.}

\begin{document}
\raggedbottom

\begin{abstract}

Given a query interval $q$, an \emph{overlap reporting} query returns all data intervals that intersect $q$. Such queries arise naturally in temporal, uncertain, and interval-valued data. However, the output size, i.e., the number of intervals intersecting $q$, can be very large. Independent sampling offers an alternative that returns a small representative sample of the overlap answer. Existing interval samplers use sampling probabilities determined solely by query-independent weights, and thus cannot distinguish intervals by how much they overlap $q$. We introduce \emph{independent overlap-aware sampling} (IOAS), which draws independent samples from the overlapping intervals, returning each interval $I$ with probability proportional to $w(I,q)=\alpha(I)+\beta(I)\cdot|I\cap q|$. Here, $\alpha(I)$ and $\beta(I)$ are nonnegative parameters of $I$: $\alpha(I)$ contributes a query-independent term, and $\beta(I)$ scales the overlap length $|I\cap q|$. As the weight $w(I,q)$ depends on the query $q$ and is known only when the query arrives, directly applying existing weighted samplers would require enumerating the overlap answer before sampling.

We develop static and fully dynamic indexes that support this query-dependent sampling without enumerating the overlap answer. For a set of $n$ data intervals, our static index uses $O(n)$ space and returns $t$ samples in $O(\log^2 n + t)$ time, independent of the answer size; a practical variant, which we implement, takes $O(\log^2 n + t\cdot\log\log n)$ time. Our fully dynamic index uses $O(n)$ space, supports interval insertions and deletions, and answers queries in $O(\log^2 n + t\cdot\log n)$ time. Experiments on five real-world datasets show that our indexes often reduce query time by an order of magnitude or more in both static and fully dynamic settings, with construction time, memory usage, and update time comparable to those of state-of-the-art overlap reporting indexes.

\end{abstract}




\maketitle

\section{Introduction}
\label{sec:intro}

Many applications manage objects that span one-dimensional extents rather than single points. Such an object is naturally modeled as an interval $[\ell,r]$ over an ordered domain, such as time or a numeric attribute, and interval types are natively supported in mainstream systems, including PostgreSQL, Oracle, IBM DB2, and Microsoft SQL Server~\cite{km12}.
In temporal and versioned databases, each record or version carries the validity interval during which it was current~\cite{maj+17,ri86}. In uncertain databases, an imprecise value is represented by the interval in which the actual value is known to lie~\cite{ckp03,ds04}.
In financial databases, the fluctuation of an asset price within each recording period is summarized by a minimum--maximum interval~\cite{a24}.

One of the most fundamental operations on interval data is the {\em overlap reporting query}. Given a set $\mathcal{S}$ of $n$ intervals and a query interval $q$, it returns $\Ov(q)$, the set of all intervals in $\mathcal{S}$ that overlap $q$.
If the endpoints of $q$ coincide, $q$ is a point and the query reduces to classical {\em interval stabbing}.
In a temporal database, $\Ov(q)$ contains the record versions
valid in the queried window; in an uncertain database, it contains the objects whose value may fall in the queried range.
This query has been studied for decades. The classical interval tree~\cite{e80} uses $O(n)$ space and reports the answer in $O(\log n + k)$ time, where $k=|\Ov(q)|$ is the output size; recent structures such as HINT and LIT answer overlap queries with high throughput on modern hardware~\cite{cbm22,gpn24}.

However, for certain applications, the output size $k$ can be very large, making the query time prohibitively expensive. For example, over a busy window, a single query may return tens of thousands of taxi trips in a city trace~\cite{bm25} or millions of jobs in a cluster trace~\cite{vpk+15,rtm+10,zhb11}. Fortunately, in many practical scenarios, such as online aggregation \cite{hhw97}, interactive analytics \cite{amp+13}, and query optimization \cite{cmn98}, returning the entire result set is unnecessary; a small set of representative samples often suffices. This has motivated the following two research directions.

\extraspacing{\bf Independent range sampling (IRS).}
Given a query interval $q$ and a sample size $t$, an IRS query draws $t$ intervals at random from $\Ov(q)$ rather than returning the whole answer~\cite{hqt14,aw17,t22,a24,a26firas}.
The returned samples must be independent,
not only within one query but also across queries;
this independence yields unbiased estimators for approximate aggregation, faithful downsampling for visualization, and fresh samples on every execution for result diversification.
Existing structures support two sampling semantics.
Under {\em uniform} IRS~\cite{hqt14}, every interval of $\Ov(q)$ is returned with probability $1/k$; the best known structure answers such a query in $O(\log^2 n+t)$ time with $O(n)$ space~\cite{a26firas}.
Under {\em weighted} IRS~\cite{aw17}, each interval $I$ is associated with a query-independent weight $w(I)$ and is returned with probability proportional to $w(I)$; the best known structure requires $O(\log^2 n+t\log n)$ query time and $O(n\log n)$ space~\cite{a24}.
In both cases, the sampling preference is fixed
prior to the arrival of query $q$ such that $q$ only decides membership of the intervals in $\Ov(q)$.

\extraspacing{\bf Relevance reporting.}
Instead of sampling, {\em relevance reporting} returns only the most relevant part of the answer~\cite{bm25}.
The {\em relevance} of an interval to the query is defined through their geometric relation: the simplest form is the overlap length $|I\cap q|$, while the other forms of Bouros and Mamoulis~\cite{bm25} normalize it by the length of $I$, of $q$, or of $I\cup q$.
{A {\em top-$k$} (ranking) query returns the most relevant intervals up to a requested count; a {\em filtering} query returns all intervals whose relevance exceeds a threshold.}
These scores capture natural tasks such as finding the social-network users whose activity covers most of a rumor's time window~\cite{bm25}.

\extraspacing{\bf Motivating applications.}
The two directions above leave a gap: neither samples $\Ov(q)$ with probabilities that grow with how much each interval overlaps the query. To see this gap in practice, consider {\em cloud workload trace analytics}~\cite{vpk+15,rtm+10,zhb11}. A cloud cluster continuously logs the jobs it executes; each job spans the interval from its start to its completion and records resource-usage signals, such as CPU, memory, and I/O consumption.
Cluster operators query these workload traces to account for usage, plan capacity, and analyze incidents, typically by examining the jobs active in a high-load window $q$. A common operation is to estimate how the total consumption inside $q$ is divided among the tenants or services that submitted the jobs.

\begin{figure}[t]
    \centering
    \setlength{\parskip}{0pt}
    \captionsetup{skip=4pt}
    \includegraphics[width=76.28mm]{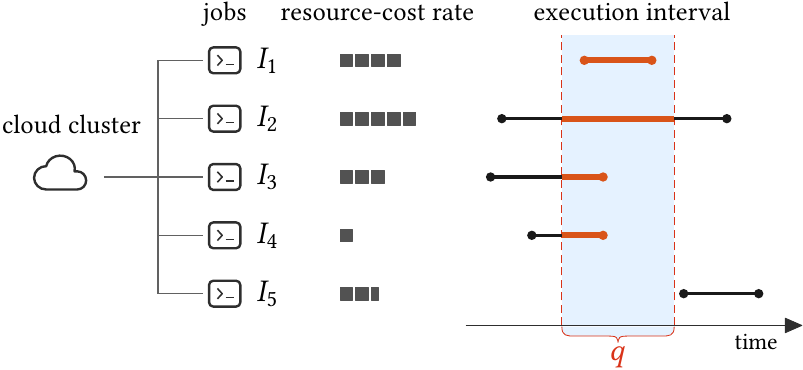}\par
    \caption{A cloud workload trace with five jobs. Each job \(I_i\)
    runs over an execution interval on the timeline; the number of adjacent
    blocks encodes its resource-cost rate. The shaded region is the query
    window \(q\), and the highlighted portions are the overlaps
    \(I_i\cap q\). All base costs are zero in this example.
    }
    \label{fig:cluster-trace}
    \Description{I1 runs entirely inside the query window and I2 spans it at the highest rate. I3 and I4 enter from the left and finish together. I3 has three rate blocks and I4 has one, giving I3 three times the cost for the same overlap. I5 starts too late to contribute. Its rate icon shows two full blocks and one half-width block.}
\end{figure}

What matters for each active job is its {\em contribution} to the load, which has two parts.
The first is a fixed {\em base cost} that the job incurs simply by running in the window, such as its scheduling and startup overhead.
The second is a usage cost that grows with two quantities: the job's {\em resource-cost rate} --- a single scalar summarizing its usage signals in a common cost unit --- and the time it spends inside $q$.
This rate varies widely from job to job: a resource-hungry job costs far more per unit time than a lightweight one.
Figure~\ref{fig:cluster-trace} shows five jobs with all base costs
set to zero. \(I_1\) runs entirely inside the window, so its whole duration
counts. \(I_2\) covers the entire window at the highest rate and therefore
contributes the most. \(I_3\) and \(I_4\) overlap \(q\) for the same
duration, but \(I_3\) contributes three times as much because its rate is
three times higher. \(I_5\) does not overlap \(q\) and is excluded from the
overlap answer.

To estimate how the total contribution is distributed among tenants, it suffices to draw random samples in which each job is sampled with probability proportional to its contribution.
The fraction of samples belonging to a tenant is an unbiased estimate of that tenant's share. However, uniform and weighted IRS~\cite{hqt14,aw17} assign each interval a weight independent of $q$, and thus cannot capture how much of a job falls within the query window.
Relevance reporting~\cite{bm25}, on the other hand, returns only the highest-ranked jobs, potentially discarding jobs that collectively account for a substantial fraction of the total contribution.
It is therefore better suited to identifying jobs with the largest individual contributions, such as those responsible for an incident.

The same need arises in other trace-analytics workloads.
In network traffic analysis~\cite{ekm+04}, a flow record spans the interval of a communication and carries traffic measurements such as bytes or packets; for a traffic-spike window, what matters is how much traffic each flow carries inside the window.
In distributed tracing~\cite{sbb+10,kmb+17}, a request passes through many services, each recording the interval it spent on the request; for a latency-incident window, what matters is how much of that time falls inside $q$.

\extraspacing{\bf Independent overlap-aware sampling (IOAS).}
To meet this need, we propose {\em independent overlap-aware sampling}. Like IRS, it draws a random sample of $\Ov(q)$; unlike IRS, each interval is drawn with probability proportional to an {\em overlap-aware weight} that grows with how much it overlaps the query. Specifically, the weight of an interval $I\in \Ov(q)$ is:
\myitems{
    \item $\operatorname{w}(I,q) = \alpha(I) + \beta(I)\cdot|I\cap q|$, where $\alpha(I)$ and $\beta(I)$ are nonnegative parameters of $I$: $\alpha(I)$ contributes a query-independent term, and $\beta(I)$ scales the overlap length $|I\cap q|$.
}
In the cloud workload trace example, $\alpha(I)$ is the job's base cost and $\beta(I)$ its resource-cost rate, so $\operatorname{w}(I,q)=\alpha(I)+\beta(I)\cdot|I\cap q|$ is precisely the job's contribution: its base cost plus the usage it accumulates over its overlap with $q$. Given $q$ and a sample size $t$, an IOAS query returns $t$ samples, each drawn independently with probability proportional to $\operatorname{w}(I,q)$ over the answer $\Ov(q)$.

\extraspacing{\bf Technical challenges.}
For a fixed query $q$, the target distribution of IOAS resembles weighted sampling with weight $\operatorname{w}(I,q)$.
A straightforward solution is to materialize the overlap answer $\Ov(q)$, evaluate the weight of each interval in it, and sample from the resulting discrete distribution.
This baseline is exact, but it spends $\Omega(k)$ time per query, no matter how few samples are requested --- precisely the cost that sampling is meant to avoid.

Existing index structures do not remove this cost.
A weighted IRS index precomputes, over its query-independent weights, the auxiliary structure used for sampling~\cite{a24}.
The weight $\operatorname{w}(I,q)$, however, is known only when $q$ arrives, and rebuilding that structure per query would touch every interval in $\Ov(q)$.
Relevance-reporting indexes do not help either: they maintain upper and lower bounds on relevance scores~\cite{bm25}, which let a top-$k$ search prune the intervals that cannot rank among the top answers. A sampler can prune no interval, since every interval of $\Ov(q)$ must be returned with probability proportional to its weight, no matter how small the weight is.
To beat the $\Omega(k)$ barrier, a sampler must draw each sample without inspecting the $k$ intervals of $\Ov(q)$ one by one.
The obstacle is that each weight $\operatorname{w}(I,q)$ can be neither precomputed nor approximated, since any error would bias the sampling probabilities.

The central challenge is to draw each sample with its query-dependent probability at a per-query cost linear in the sample size $t$ rather than the answer size $k$.
A further challenge is that interval data are often dynamic, with insertions and deletions between queries.

\extraspacing{\bf Contributions.} This paper makes the following contributions.

{\noindent\uline{The IOAS problem.} We formulate independent overlap-aware sampling. To our knowledge, it is the first interval-sampling problem whose sampling probabilities are overlap-aware rather than fixed before the arrival of the query.}

{\noindent\uline{A two-step sampling framework.}
We propose an interval-tree-based framework that draws each sample in two steps: first draw a piece from the tree's $O(\log n)$-piece decomposition of $\Ov(q)$, then sample an interval inside the piece. Existing methods for uniform and weighted IRS~\cite{a24,a26firas} also sample a piece and then an interval inside it, but they do not directly extend to overlap-aware weights. We design decompositions of the overlap answer that let us sample from each piece in polylogarithmic time without enumerating all $k$ overlapping intervals.}

{\noindent\uline{IOAS samplers.} {Based on the framework, we develop two IOAS samplers. The theoretical sampler uses $O(n)$ space and answers a query in $O(\log^2 n+t)$ time. The practical sampler, which we implement, uses the same space and answers a query in $O(\log^2 n+t\cdot\log\log n)$ time. When $\beta(I)=0$ for all intervals $I$, our structure supports weighted IRS in $O(n)$ space with $O(\log^2 n+t)$ query time, an $O(\log n)$-factor improvement over AWIT~\cite{a24} in both space and the per-sample cost.}}

{\noindent\uline{Support for dynamic updates.} We further extend our practical IOAS structure into a fully dynamic structure that supports inserting and deleting intervals. The dynamic structure keeps $O(n)$ space and answers a query in $O(\log^2 n+t\cdot\log n)$ time. The only price in query time is a higher per-sample time, from $O(\log\log n)$ to $O(\log n)$. Its update time has no nontrivial worst-case guarantee, yet stays competitive with the state-of-the-art dynamic overlap reporting index in our experiments.}

{\noindent\uline{Experimental evaluation.} We implement our structures and evaluate them on five real-world datasets. Our samplers often reduce query time by an order of magnitude or more compared with the baselines: typically $4\times$ to over $400\times$ in the static setting, where the margin widens as the overlap answer grows, and $2.8\times$--$20.2\times$ in the fully dynamic setting. Meanwhile, our construction time, memory, and update time stay comparable to those of state-of-the-art overlap reporting indexes~\cite{cbm22}.
For weighted IRS, our sampler answers queries $2.6\times$--$3.6\times$ faster than AWIT~\cite{a24} and $2.0\times$--$2.8\times$ faster than a weighted extension of FIRAS~\cite{a26firas}, while using less index memory.
}

\par\ifdim\dimexpr\pagegoal-\pagetotal\relax<8\baselineskip\filbreak\fi
\section{Preliminaries}
\label{sec:problem_and_preliminaries}

This section defines the IOAS problem %
and introduces the array-sampling primitives used by our structures. Table~\ref{tab:notation}\nopagebreak{} summarizes the main notations. %
Throughout the paper, we assume the standard Random Access Machine (RAM) model~\cite{ps85}, in which arithmetic and comparison on real values and integers of $O(\log n)$ bits
can be performed in constant time.
Moreover,
a uniformly random sample from $[0, x]$, for any real $x > 0$, can be %
{drawn}
in constant time.

\begin{table}[t]
\centering
\footnotesize
\setlength{\tabcolsep}{3pt}
\captionsetup{skip=4pt}
\caption{Summary of notations.}
\label{tab:notation}
\begin{tabular*}{\columnwidth}{@{\extracolsep{\fill}}ll@{\hspace{12pt}}ll@{}}
\toprule
{Notation} & Meaning & Notation & Meaning \\
\midrule
$\S, n$ & Input intervals and their number &
$\T, c_v$ & Interval tree, key of node $v$ \\
$q, t, \Ov(q)$ & Query, sample size, overlap answer &
$\sigma_v, \S_v$ & Intervals stored at $v$, in the subtree of $v$ \\
$\alpha(I),\beta(I)$ & Query-independent parameters of $I$ &
$\mathcal P(q), P$ & Pieces of $\Ov(q)$, a piece \\
$\operatorname{w}(I,q), \operatorname{W}(q)$ & Weight of $I$, total weight of $\Ov(q)$ &
$L_v^\ell, L_v^r, A_\T$ & In-node arrays of $v$, global array \\
\bottomrule
\end{tabular*}
\end{table}

\subsection{Problem Definition} \label{sec:pre:problem}

Each {\em closed interval} is represented by $I = [I.\ell, I.r]$, where $I.\ell, I.r\in \real$ and $I.\ell \le I.r$.
The {\em length} of an interval $I$, denoted as $|I|$, is $I.r - I.\ell$.
The intersection of two intervals $I_1 = [I_1.\ell, I_1.r]$ and $I_2 = [I_2.\ell, I_2.r]$ is $I_1\cap I_2 = [\max\set{I_1.\ell, I_2.\ell}, \min\set{I_1.r, I_2.r}]$, which is empty when its lower endpoint exceeds its upper one. {We refer to $|I_1\cap I_2|$ as the {\em overlap length} of $I_1$ and $I_2$.}

In the {\em Independent Overlap-Aware Sampling} (IOAS) problem, the input is a set \(\mathcal{S}\) of \(n\) closed intervals, called {\em data intervals}. Each data interval $I$ is associated with two {\em nonnegative} parameters $\alpha(I)$ and $\beta(I)$, which we call the {\em $\alpha$-value} and the {\em $\beta$-value} of $I$.
Consider a query interval $q = [q_\ell, q_r]$. The {\em overlapping set}
is the set of data intervals that intersect
$q$:
\myeqn{
    \Ov(q) = \set{I\in\mathcal{S}: I\cap q\neq\emptyset}. \label{eqn:R_q}
}
Note that $\Ov(q)$ may contain an interval $I$ that only touches an endpoint of $q$, in which case the overlap length $|I\cap q|$ is zero. For each interval $I\in \Ov(q)$, its {\em overlap-aware weight} is defined as
\myeqn{
    \operatorname{w}(I,q) = \alpha(I)+\beta(I)\cdot|I\cap q|. \label{eqn:w_alpha_beta}
}
Let $\operatorname{W}(q) = \sum_{I\in \Ov(q)} \operatorname{w}(I,q)$ be the total weight of $\Ov(q)$. We assume $\operatorname{W}(q)>0$ throughout.

The goal of the IOAS problem is to build a data structure (IOAS sampler) on $\S$ that supports the IOAS queries defined as follows:

\begin{definition}[Independent Overlap-aware Sampling Query]\label{def:ioas_query}
Given a query interval $q$ and an integer $t\ge 1$, the query returns $t$ samples with replacement\footnote{Sampling without replacement reduces to sampling with replacement using asymptotically the same number of samples~\cite{hqt14}.}
from $\Ov(q)$
satisfying the following:
\myitems{
    \item for each sample, each $I\in\Ov(q)$ is returned with probability $\operatorname{w}(I,q)/\operatorname{W}(q)$ independently;
    \item the samples obtained in a query must be independent of the sampling results of all previous queries.
}

\end{definition}

By definition of IOAS query, an interval's sampling probability depends on the extent of its overlap with the query.
In the weight $\operatorname{w}(I,q)=\alpha(I)+\beta(I)\cdot|I\cap q|$, the term $\alpha(I)$ is query-independent, while the term $\beta(I)\cdot|I\cap q|$ grows with the overlap length with $q$.

When $\beta(I) = 0$ for every interval, IOAS reduces to the weighted IRS problem, where in each sample, each interval is returned with probability $\alpha(I)/\operatorname{W}(q)$. We refer to this version as the {\em $\alpha$-only IOAS} problem. In contrast, when $\alpha(I) = 0$ for every interval, each interval $I$ is returned with probability $\beta(I)\cdot|I\cap q|/\operatorname{W}(q)$ in each sample. We refer to this version as the {\em $\beta$-only IOAS} problem.

\subsection{Basic Sampling Primitives} \label{sec:pre:primitives}

\noindent
{\bf Alias structure.}
Let \(\mathcal X=\{x_1,\ldots,x_m\}\) be a collection where each element \(x_i\) has weight \(w(x_i)\ge0\), with \(\sum_{i} w(x_i)>0\). A {\em weighted sample query} on $\mathcal X$ draws an element such that each \(x_i\) is returned with probability \(w(x_i)/\sum_{i} w(x_i)\). It is known that
there exists a data structure,
known as Walker's alias structure~\cite{w77},
on $\mathcal X$ which can be constructed in \(O(m)\) time and $O(m)$ space
such that each weighted sample from $\mathcal X$ can be drawn in \(O(1)\) time.

\noindent
{\bf Array range sampling.}
Let $\mathcal{A}$ be an array of $m$ items, where $\mathcal{A}[i]$ has weight $w_i\ge0$ for $i\in[1,m]$.
The {\em array range sampling} problem is to build a structure supporting this query:
\myitems{
    \item Given two integers $\ell$ and $r$ with $1\le \ell \le r\le m$ and an integer $t > 0$, return $t$ independent weighted samples from the subarray $\mathcal{A}[\ell{:}r]$ (i.e., the items $\mathcal{A}[\ell], \mathcal{A}[\ell+1], \ldots, \mathcal{A}[r]$).
    \vspace{1mm}
    \item Analogous to IOAS, the samples obtained in a query must be independent of the sampling results of all previous queries.
}
The array range sampling problem has been well-studied in~\cite{aw17, t22, zjw23}.
The best known upper bounds are due to Afshani and Wei~\cite{aw17}:
\vspace{-2mm}
\begin{lemma}[Range Sampling Lemma~\cite{aw17}]
\label{lmm:range-sampling}
There is a data structure on $\mathcal{A}$ of \(O(m)\) space that can be constructed in $O(m)$ time such that each array range sampling query can be answered in \(O(t)\) time.
\end{lemma}
\vspace{-2mm}

We use this lemma to derive our theoretical results.
Our implementation adopts the structures of Tao~\cite{t22} and Zhang et al.~\cite{zjw23} which are more practical yet with
slightly worse upper bounds.

\subsection{Interval Tree and Overlap Reporting} \label{sec:pre:interval-tree} \label{sec:query-decomposition}

All our samplers use an {\em interval tree}, a classical structure for {\em overlap reporting}.
Given a query interval $q$, an overlap reporting query returns the overlapping set $\Ov(q)$.

\extraspacing{\bf The interval tree~\cite{e80}.}
We construct the interval tree $\T$ on a set $\S$ of intervals recursively.
If $\S$ is empty, so is $\T$. Otherwise,
the {\em key} $c_u$ of the root $u$ is the median of the $2|\S|$ interval endpoints. We partition $\S$ into three disjoint subsets:
\myitems{
    \item $\sigma_u = \{I \in \S \mid c_u \in I\}$: the intervals containing $c_u$;
    \item $\S_\ell = \{I \in \S \mid I.r < c_u\}$: the intervals entirely to the left of $c_u$;
    \item $\S_r = \{I \in \S \mid I.\ell > c_u\}$:  the intervals entirely to the right of $c_u$.
}
The root $u$ stores two {\em in-node arrays}:
(i) $L_u^\ell$: a sorted list of $\sigma_u$ by the left endpoints
in non-decreasing order, and
(ii) $L_u^r$: a sorted list of $\sigma_u$ by the right endpoints in non-increasing order.
Moreover, the left and right subtrees of $u$ are the interval trees constructed recursively on $\S_\ell$ and $\S_r$, respectively.
The interval tree $\T$ has height $O(\log n)$ and uses $O(n)$ space.

Consider a node $v$; let $\subtree(v)$ denote the subtree rooted at $v$ and $\S_v=\bigcup_{w\in\subtree(v)}\sigma_w$ the set of all the intervals stored in  $\subtree(v)$.
The {\em domain interval} of $v$, denoted by $\I_v$, is defined as $[\ell_{\min}(\S_v), r_{\max}(\S_v)]$, where
$\ell_{\min}(\S_v)$ and $r_{\max}(\S_v)$ are the smallest and the largest
endpoints in $\S_v$, respectively.
Thus $I\subseteq\I_v$ for every $I\in\S_v$.

\extraspacing{\bf Overlap reporting.}
Given $q=[q_\ell,q_r]$,
the overlapping set $\Ov(q)$ can be retrieved with $\T$ as follows.
Descend two {\em search paths} starting from the root of $\T$ for $q_\ell$ and $q_r$, respectively, by the standard binary search.
Specifically, for a value $x$, at a node $u$, the search path
descends left if $x<c_u$ and right if $x>c_u$, and stops when $x=c_u$ or $u$ is a leaf.
Denote these two search paths by $\pi_\ell$ and $\pi_r$, respectively for $q_\ell$ and $q_r$. Define the following two types of nodes:

\myitems{
    \item {\em boundary-path nodes}: the nodes that are on either $\pi_\ell$ or $\pi_r$;
    \item {\em canonical nodes}: child nodes of a boundary-path node that are on neither path, with domain intervals fully contained in $q$.
}

{For a canonical node $v$, every interval $I\in\S_v$ satisfies $I\subseteq\I_v\subseteq q$, which we refer to as the {\em query-containment property}.
Hence, all the intervals in $\S_v$ overlap $q$, and we can directly report $\S_v$.}

For a boundary-path node $v$, the intervals stored in $\sigma_v$, however,
may or may not overlap with $q$ depending on three different cases:
\myitems{
    \item if $q_\ell\le c_v\le q_r$, every interval in $\sigma_v$ contains $c_v$ and overlaps $q$; thus $\sigma_v \subseteq \Ov(q)$;
    \item if $q_r<c_v$, an interval overlaps $q$ {\em if and only if} its left endpoint is at most $q_r$; thus, $L_v^\ell(q_r) \subseteq \Ov(q)$, where $L_v^\ell(q_r)$ is the {\em prefix} of the in-node array $L_v^\ell$ of all intervals with left endpoints $\leq q_r$;
    \item if $c_v<q_\ell$, an interval overlaps $q$ {\em if and only if} its right endpoint is at least $q_\ell$; thus, $L_v^r(q_\ell) \subseteq \Ov(q)$, where $L_v^r(q_\ell)$ is the {\em prefix} of the in-node array $L_v^r$ of all intervals with right endpoints $\geq q_\ell$.
}
In either of these cases for a boundary-path node $v$,
the overlapping intervals can be retrieved by scanning the corresponding in-node arrays $L_v^\ell$ or $L_v^r$ until the first interval disjoint with $q$ is met.

\begin{figure}[t]
    \centering
    \setlength{\parskip}{0pt}
    \captionsetup{skip=4pt}
    \includegraphics[width=0.88\linewidth]{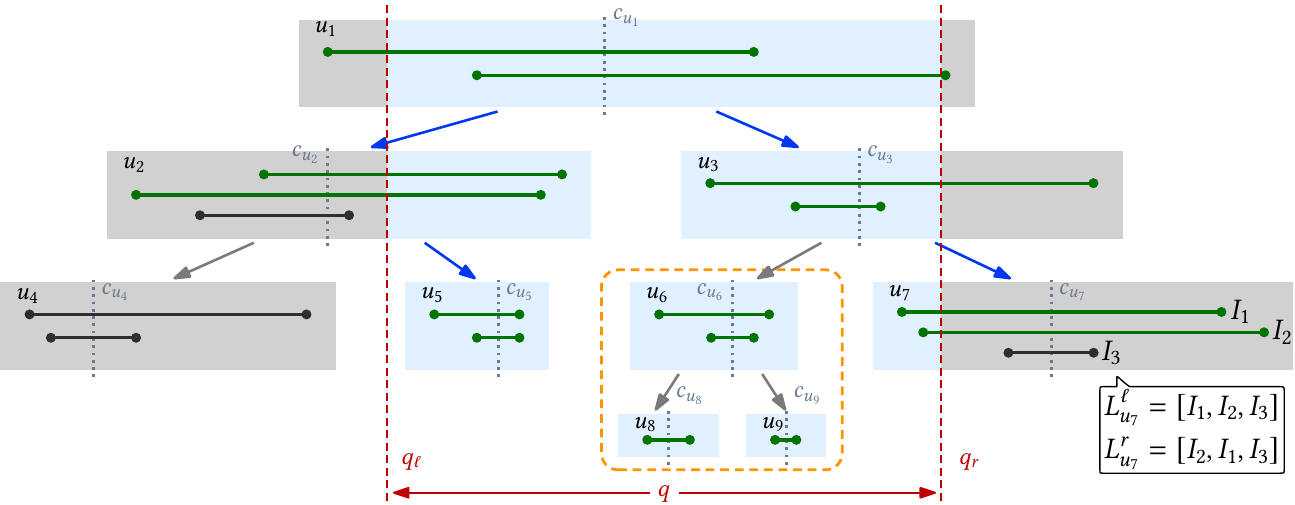}\par
    \caption{Piece decomposition for a query \(q=[q_\ell,q_r]\). Each gray block is a node with its stored intervals and its key (dotted line); the green intervals overlap \(q\). The blue arrows mark the two search paths, and the dashed box marks the canonical subtree.}
    \label{fig:interval_tree_decomposition}
    \Description{The left search follows u1, u2 and u5. The right search follows u1, u3 and u7. Between the paths, the entire subtree rooted at u6, including u8 and u9, lies inside the query. At u7, I1 and I2 overlap the query, while I3 starts after it ends.}
\end{figure}

\extraspacing{\bf Piece decomposition.}
We call the set of intervals collected at each boundary-path or canonical node a {\em piece}.
Specifically,
the {\em boundary piece} of a boundary-path node $v$ is the overlapping intervals of $\sigma_v$, and the {\em canonical piece} of a canonical node $v$ is $\S_v$.
Let $\mathcal P(q)$ denote the collection of all pieces.
The following lemma is folklore, and its proof is given in Appendix~\ref{app:interval_tree_candidate_discovery}.

\vspace{-1mm}

\begin{lemma}[Piece decomposition]\label{lmm:boundary_path_canonical_node}
For any query interval $q$, the pieces in $\mathcal P(q)$ are pairwise disjoint, and $\Ov(q)=\bigcup_{P\in\mathcal P(q)}P$; moreover, $|\mathcal P(q)|=O(\log n)$.
\end{lemma}

\vspace{-1mm}

Given any query $q$, there are $O(\log n)$ boundary-path nodes and $O(\log n)$ canonical nodes, and the time spent at each such node $v$ is $O(1+k_v)$, where $k_v$ is the number of intervals reported at $v$. Summing over all nodes, the query takes $O(\log n+|\Ov(q)|)$ time.

\extraspacing \textit{\textbf{Example.}
Consider the query \(q\) in Figure~\ref{fig:interval_tree_decomposition}.
The search paths are \(\pi_\ell=(u_1,u_2,u_5)\) and \(\pi_r=(u_1,u_3,u_7)\), giving five boundary-path nodes.
The keys of \(u_1\), \(u_3\), and \(u_5\) fall in \(q\), so their boundary pieces are the full sets \(\sigma_{u_1}\), \(\sigma_{u_3}\), and \(\sigma_{u_5}\).
The key of \(u_2\) satisfies \(c_{u_2}<q_\ell\), so its piece is the prefix \(L_{u_2}^r(q_\ell)\), the first two intervals of \(L_{u_2}^r\); the key of \(u_7\) satisfies \(q_r<c_{u_7}\), so its piece is the prefix \(L_{u_7}^{\ell}(q_r)=[I_1,I_2]\).
Of the off-path children, \(u_4\) lies entirely to the left of \(q_\ell\), whereas \(\I_{u_6}\subseteq q\); hence \(u_6\) is the only canonical node, with canonical piece \(\S_{u_6}\).
These six pieces form a disjoint partition of \(\Ov(q)\). \qed}

\section{A Two-Step Sampling Framework}
\label{sec:interval_tree_candidate_discovery}
\label{sec:sampling-template}
\label{sec:compact-representation}

This section introduces the sampling framework shared by all our samplers. Recall from Section~\ref{sec:query-decomposition} that the overlap reporting process decomposes \(\Ov(q)\) into \(O(\log n)\) disjoint pieces (Lemma~\ref{lmm:boundary_path_canonical_node}). Building on this decomposition, we reduce the problem of sampling from \(\Ov(q)\) to a two-step process for each output: first sample a piece from all positive-weight pieces and then sample one interval inside it.
Sections~\ref{sec:fixed_weight_component} and~\ref{sec:overlap_component} implement this framework for the \(\alpha\)-only and \(\beta\)-only IOAS problems, respectively. Section~\ref{sec:full_ioas} combines the two samplers for full IOAS.

\extraspacing{\bf The two-step framework.}
Consider a nonnegative interval weight function $w: \S \mapsto  \mathcal{R}_{\geq 0}$ which
is to be specified later in different problem settings.
For any set $X$ of intervals, \(\operatorname{W}(X)=\sum_{I\in X}w(I)\)
is the total weight of $X$.
Our goal is to draw an
interval with probability \(w(I)/\operatorname{W}(\Ov(q))\). Because the
pieces \(\mathcal P(q)\) form a disjoint partition of \(\Ov(q)\), conceptually, we can perform the sampling
in two steps:
first choose a piece \(P\in\mathcal P(q)\) with
probability \(\operatorname{W}(P)/\operatorname{W}(\Ov(q))\), then sample
interval $I \in P$ with probability \(w(I)/\operatorname{W}(P)\).
Clearly, each interval $I$ will be sampled with the desired probability:
\[
    \frac{\operatorname{W}(P)}{\operatorname{W}(\Ov(q))}
    \cdot
    \frac{w(I)}{\operatorname{W}(P)}
    =
    \frac{w(I)}{\operatorname{W}(\Ov(q))} .
\]
Algorithm~\ref{alg:query_template} shows the detailed pseudocode of this query procedure.
Given \(q\) and a sample size \(t\), the {\em setup phase} works as follows:
\begin{itemize}[leftmargin = *]
\item computes the
total weight \(\operatorname{W}(P)\) for each piece \(P\in\mathcal P(q)\),
\item prepares a {\em piece sampler} \(\mathcal D_P\) that supports independent
sampling for intervals $I$ from \(P\) with probability proportional to \(w(I)\), and
\item builds a top-level alias structure $\mathcal{A}(\mathcal{P}(q))$ over all $P\in\mathcal{P}(q)$ with positive weight \(\operatorname{W}(P)\).
\end{itemize}

{In the {\em sampling phase}, to avoid redundant sampling preparation overhead, we draw $t$ samples in a batch manner rather than sampling them one by one.
In the first step (Line~\ref{alg:line:pieces}), we independently draw a sequence of $t$ pieces with replacement using $\mathcal{A}(\mathcal{P}(q))$, one for each requested sample. These pieces serve only as intermediate choices.
In the second step (Lines~\ref{alg:line:foreach}--\ref{alg:line:replace}), for each distinct piece $P$ appearing $t_P$ times in the sequence, we draw $t_P$ independent intervals from $P$ in batch using $\mathcal{D}_P$. We then replace the occurrences of $P$ in the sequence with the sampled intervals, one per occurrence.
Since $\sum_P t_P=t$, the query returns exactly $t$ intervals (Line~\ref{alg:line:return}). By construction, the sampled pieces are mutually independent, and the intervals are drawn independently given these pieces. Consequently, all $t$ resulting samples are mutually independent, each following the probability distribution derived above. A formal proof is provided in Appendix~\ref{app:linear_overlap_details}.}

As we will see shortly, all our proposed samplers implement this two-step framework.
They are only different in:
\begin{itemize}[leftmargin = *]
\item how to compute the weight $\operatorname{W}(P)$ for each piece $P \in \mathcal{P}(q)$;
\item how to sample an interval $I$ from $P$ with probability proportional to $w(I)$.
\end{itemize}

\begingroup
\def\algolocalskip{\smallskip\def\algolocalskip{\vspace{-5mm}}}
\SetAlgoSkip{algolocalskip}
\begin{algorithm}[t]
\LinesNumbered
\caption{The two-step sampling framework}
\label{alg:query_template}

\KwIn{query interval \(q\), sample size \(t\)}

\KwOut{\(t\) independent samples from \(\Ov(q)\), each interval \(I\) returned with probability \(w(I)/\operatorname{W}(\Ov(q))\)}
compute the pieces \(\mathcal P(q)\)\;

\ForEach{piece \(P\in\mathcal P(q)\)}{
  compute \(\operatorname{W}(P)\) and prepare a piece sampler \(\mathcal D_P\)\;
}

build the alias structure \(\mathcal A(\mathcal P(q))\) over all the pieces with positive weight \(\operatorname{W}(P)\)\;

draw \(t\) pieces independently with replacement using \(\mathcal A(\mathcal P(q))\), forming a sequence of length \(t\)\label{alg:line:pieces}\;

\ForEach{piece \(P\) occurring \(t_P\) times in the sequence\label{alg:line:foreach}}{
  use \(\mathcal D_P\) to draw \(t_P\) independent samples from \(P\)\;
  replace the occurrences of \(P\) by these samples, one each\label{alg:line:replace}\;
}

\Return the resulting sequence of \(t\) intervals\label{alg:line:return}\;
\end{algorithm}
\endgroup

\extraspacing{\bf Representing pieces as subarrays.}
Recall that our goal is to perform sampling without touching
every interval in $\Ov(q)$ and with an overall $O(n)$ space.
To efficiently compute $W(P)$ and perform sampling from each piece $P \in \mathcal{P}(q)$,
we want to store all the intervals in $P$
contiguously along with their weights in an array.
With such an array, the computation of $W(P)$ and the sampling from $P$ can be achieved respectively by array range sum queries and array range sampling queries (which can be solved with the sampler stated in Lemma~\ref{lmm:range-sampling}).

To achieve this, we ``flatten'' the whole interval tree $\T$ into a {\em global array} $A_\T$ of length $n$ as follows.
First, we perform an in-order traversal on $\T$ to obtain a node order.
Second, we append the intervals in $\sigma_v$ of node $v$ following the node order to the global array $A_\T$.
For each node $v$, we record the index range where its intervals in $\sigma_v$ are stored in $A_\T$.
By the standard aggregation technique,
we further record the index range $[s_v, e_v]$ for each node $v$ where all intervals in $\S_v$ are stored in $A_\T$.
As a result,
every piece of \(\mathcal P(q)\) can be represented by a subarray: a boundary piece
is a prefix of an in-node array, while a canonical piece is a subarray of
\(A_\T\).
This gives an \(O(n)\)-space {\em compact representation} of
\(\Ov(q)\).

\extraspacing{\bf Importance of flattening.}
Flattening is designed to store canonical pieces as contiguous ranges of a single global array. This representation allows sampling from a canonical piece to be reduced to one-dimensional range sampling while maintaining linear space complexity.
Without flattening, a straightforward implementation would store a separate array at each node of the interval tree, containing all intervals in its subtree. Since each interval belongs to the subtrees of its $O(\log n)$ ancestors, it would be duplicated $O(\log n)$ times, resulting in $O(n\log n)$ space complexity.

\extraspacing \textit{\textbf{Example.}
Continuing with Figure~\ref{fig:interval_tree_decomposition}, an in-order traversal visits the nodes of \(\subtree(u_6)\) --- \(u_8\), \(u_6\), \(u_9\) --- consecutively, so the canonical piece \(\S_{u_6}\) occupies a single range \(A_\T[s_{u_6}{:}e_{u_6}]\).
The compact representation \(\mathcal P(q)\) thus consists of this canonical range and the five boundary prefixes found in the example of Section~\ref{sec:pre:interval-tree}.
\qed}

We compute the representation at query time by locating, at each
boundary-path node, the overlapping prefix of \(L_v^\ell\) or \(L_v^r\) by
binary search, and by testing the off-path children of the boundary-path
nodes---in \(O(1)\) time each---to identify the canonical nodes. With
\(O(\log n)\) binary searches of \(O(\log n)\) time each, we obtain:

\begin{lemma}[Discovery of \(\mathcal P(q)\)]
\label{lmm:range_candidate_decomposition}
There is a data structure of \(O(n)\) space that, given any query interval
\(q\), computes the compact representation \(\mathcal P(q)\) of \(\Ov(q)\)
in \(O(\log^2 n)\) time.
\end{lemma}

\section{The $\alpha$-Only IOAS Sampler (Weighted IRS)}
\label{sec:fixed_weight_component}

This section solves the \(\alpha\)-only IOAS problem, equivalent to
{weighted IRS}. Given a query interval \(q\) and an integer \(t>0\), we
draw \(t\) independent samples from \(\Ov(q)\), returning each interval
\(I\) with probability proportional to its query-independent weight
\(\alpha(I)\).
Uniform IRS is a special case where \(\alpha(I)=1\) for each interval $I$.
In this section, without loss of generality, we assume
\(\operatorname{W}_{\alpha}(q)=\sum_{I\in\Ov(q)}\alpha(I)>0\);
otherwise, no interval can be sampled for the query $q$.
We implement the two-step framework
with weight function \(w(I)=\alpha(I)\).

A key observation is that \(\alpha(I)\) is fixed and independent of the query. By the compact representation $\mathcal P(q)$, every piece is represented as a contiguous subarray. Specifically, a boundary piece is a prefix of an in-node array either \(L_v^\ell\) or \(L_v^r\), while a canonical piece is a subarray of the global array \(A_\T\). Therefore, the weight \(\operatorname{W}_{\alpha}(P)=\sum_{I\in P}\alpha(I)\) can be computed as a range sum, and drawing samples from \(P\) proportional to \(\alpha(I)\) can be achieved by an array range sampling query (Lemma~\ref{lmm:range-sampling}), both on the corresponding array.

\extraspacing{\bf Data structure.}
We construct the following two data structures on both the global array $A_\T$ and the two in-node arrays $L_v^\ell$ and $L_v^r$ for each node $v \in \T$:
\myitems{
    \item the array range sampling structure in Lemma~\ref{lmm:range-sampling},
    which, given any subarray range $[a, b]$, can draw \(t\) independent samples proportional to \(\alpha(I)\) from the subarray in \(O(t)\) time; and
    \item prefix sums of the \(\alpha\)-values to compute the total \(\alpha\)-weight of any subarray in \(O(1)\) time.
}
These arrays have total length \(O(n)\), and each structure consumes linear space. Therefore, the space consumption of all these data structures, including the interval tree $\T$ itself, is bounded by $O(n)$.

\extraspacing{\bf Query algorithm.}
We implement Algorithm~\ref{alg:query_template} with these structures.
Given \(q\) and \(t\), we first compute the compact representation \(\mathcal P(q)\) by Lemma~\ref{lmm:range_candidate_decomposition}.
We then compute each piece weight $\operatorname{W}_{\alpha}(P)$ as a range sum using the precomputed prefix sums.
For each sampled piece $P$,
\begin{itemize}[leftmargin = *]
\item if $P$ is a boundary piece, we draw $t_P$ samples from $P$ with
the array range sampling structure on the corresponding in-node array either $L_v^\ell$ or $L_v^r$;
\item if $P$ is a canonical piece, we draw $t_P$ samples from $P$ with
the array range sampling structure on the global array $A_\T$.
\end{itemize}
As discussed in Section~\ref{sec:compact-representation},
each interval $I$ is sampled from $P$ with probability $\frac{\alpha(I)}{\operatorname{W}_{\alpha}(P)}$, and hence, the overall sampling probability is $\frac{\alpha(I)}{\operatorname{W}_{\alpha}(q)}$ as desired.

\vspace{1mm}
\extraspacing \textit{\textbf{Example.}
Consider the query $q$ in Figure~\ref{fig:interval_tree_decomposition}.
For the boundary piece $P=L_{u_7}^{\ell}[1{:}2]=[I_1,I_2]$ with $\alpha(I_1)=1$ and $\alpha(I_2)=2$, the prefix sums on $L_{u_7}^{\ell}$ give $\operatorname{W}_\alpha(P)=3$, and a range-sampling query returns $I_1$ or $I_2$ with probabilities $\frac{1}{3}$ and $\frac{2}{3}$, respectively.
For the canonical piece $\mathcal S_{u_6}$, whose four intervals occupy $A_\T[s_{u_6}{:}e_{u_6}]$, suppose the interval stored at $u_8$ has $\alpha$-value $3$ and the other three have $\alpha$-value $1$.
The prefix sums on $A_\T$ give $\operatorname{W}_\alpha(\mathcal S_{u_6})=6$, and a range-sampling query on this subarray returns the interval at $u_8$ with probability $\frac{1}{2}$ and each of the other three with probability $\frac{1}{6}$.
\qed}

\extraspacing{\bf Query time analysis.}
According to Lemma~\ref{lmm:range_candidate_decomposition},
the computational cost of \(\mathcal P(q)\) is bounded by \(O(\log^2 n)\).
Using prefix sums, we compute each piece weight $\operatorname{W}_{\alpha}(P)$ as a range sum in $O(1)$ time.
The construction of the top-level alias structure $\mathcal{A}(\mathcal{P}(q))$ on the $O(\log n)$ pieces takes $O(\log n)$ time and drawing $t$ piece samples takes $O(t)$ time.
Moreover, for each sampled piece $P$, drawing $t_P$ interval samples takes $O(t_P)$ time by the corresponding array range sampling structures.
Therefore, the overall running time of a query is bounded by $O(\log^2 n + t)$.

\begin{theorem}[$\alpha$-Only IOAS Sampler]
\label{thm:fixed_weight_irs}
There is a data structure of \(O(n)\) space that, given a query interval
\(q\) and an integer \(t\ge1\), returns \(t\) independent samples from
\(\Ov(q)\) in \(O(\log^2 n+t)\) time, drawing each interval \(I\in\Ov(q)\)
with probability \(\alpha(I)/\operatorname{W}_{\alpha}(q)\).
\end{theorem}

\noindent{\bf Comparison with AWIT~\cite{a24}.}
AWIT is the state-of-the-art index for weighted IRS. Our two-step sampling framework in Section~\ref{sec:sampling-template} follows that of AWIT: both approaches construct an interval tree, first sample a piece, and then sample an interval within that piece. However, they differ substantially in how intervals are stored and sampled.
Specifically, at each node of the interval tree, AWIT maintains not only two sorted arrays of the intervals associated with that node, but also two additional sorted arrays containing all intervals in its subtree. Consequently, each interval is stored $O(\log n)$ times, resulting in $O(n\log n)$ overall space consumption. At query time, each piece corresponds to a subarray of one of these arrays. AWIT samples an interval from a piece using binary search over the prefix sums of the weights, requiring $O(\log n)$ time per sample. This results in an overall query time of $O(\log^2 n+t\log n)$.

In contrast, our flattening technique stores the intervals in a single global array using only $O(n)$ space. It further reduces sampling from a piece $P$ to one-dimensional range sampling, which can be performed in $O(t_P)$ time by Lemma~\ref{lmm:range-sampling}, where $t_P$ denotes the number of samples drawn from $P$. As a result, our approach simultaneously improves the overall query time to $O(\log^2 n+t)$ and reduces the space complexity to $O(n)$.

\extraspacing{\bf Comparison with FIRAS~\cite{a26firas}.}
FIRAS is a unified index originally designed for overlap reporting and uniform IRS. It employs a query decomposition approach different from ours. Specifically, for $q=[q_\ell,q_r]$, FIRAS partitions $\Ov(q)$ into two types: (i) intervals whose right endpoints lie in $[q_\ell,q_r)$, and (ii) intervals containing $q_r$.
FIRAS stores all intervals in an array $A_r$ sorted by their right endpoints, where the type-(i) intervals form a contiguous range. It also constructs an interval tree, in which the type-(ii) intervals are identified by a stabbing query at $q_r$. At each node along the search path for $q_r$, these intervals form a prefix of an in-node array. Thus, FIRAS also represents $\Ov(q)$ by contiguous parts of sorted arrays.

\begingroup\sloppy
{Moreover, we note that FIRAS can be extended to support weighted IRS by building the weighted array range sampling structure of Tao~\cite{t22} on $A_r$ and the two in-node arrays at each node. A weighted IRS query can then employ our two-step sampling framework in Section~\ref{sec:sampling-template}, treating the range of type-(i) intervals in $A_r$ and the prefixes of type-(ii) intervals in the in-node arrays as pieces.}\par\endgroup

\begingroup\sloppy
{FIRAS's decomposition does not directly support overlap-aware weights because it does not distinguish intervals fully contained in $q$ from those that overlap $q$ only partially. Our piece decomposition is particularly well suited to these weights. Specifically, by the query-containment property, every interval $I$ in a canonical piece is fully contained in $q$. Consequently, its overlap-aware weight simplifies to $\alpha(I)+\beta(I)\cdot|I\cap q|=\alpha(I)+\beta(I)\cdot|I|$, which is independent of $q$. For boundary pieces, Section~\ref{sec:overlap_component} develops a novel slab decomposition to handle such weights efficiently.}\par\endgroup

\section{The $\beta$-Only IOAS Sampler}
\label{sec:overlap_component}

\definecolor{lightblue}{rgb}{0.9,0.95,1}

This section solves the \(\beta\)-only IOAS problem, drawing each interval
\(I\in\Ov(q)\) with probability proportional to the overlap-aware
weight \(\beta(I)\cdot|I\cap q|\) which is query-dependent.

\subsection{Challenges and Slab Decomposition}
\label{sec:overlap:overview}
\label{sec:overlap:segment}

\begin{figure}[t]
  \centering
  \setlength{\parskip}{0pt}
  \captionsetup{skip=4pt}
  \includegraphics[width=80.52mm]{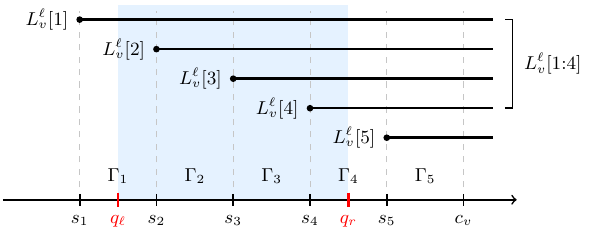}\par
  \caption{Slab decomposition at a boundary-path node $v$ with $q_r<c_v$ (here $m_v=5$). Each interval $L_v^\ell[i]$ starts at $s_i$ and runs past $c_v$; the endpoints cut $[s_1,c_v]$ into five slabs $\Gamma_1,\ldots,\Gamma_5$. The query $q$ clips $\Gamma_1$ and $\Gamma_4$, covers $\Gamma_2,\Gamma_3$ in full, and misses $\Gamma_5$; the intervals crossing these slabs form the prefix $L_v^\ell[1{:}4]$.}

  \Description{The five intervals start progressively farther to the
  right and all extend past the node key. In the numerical
  example, their start points are 0, 2, 4, 6 and 8. The
  query from 1 to 7 overlaps them for 6, 5, 3, 1 and 0
  units, respectively.}
  \label{fig:interval_bucket}
\end{figure}

The \(\beta\)-only IOAS sampler draws each interval \(I\) with
probability

\begin{small}
\[
    \frac{\beta(I)\cdot|I\cap q|}{\operatorname{W}_{\beta}(q)},
    \qquad
    \operatorname{W}_{\beta}(q)=\sum_{I\in\Ov(q)}\beta(I)\cdot|I\cap q|,
\]
\end{small}

\noindent
and without loss of generality, we assume \(\operatorname{W}_{\beta}(q)>0\).
For this problem, we implement the two-step framework with respect to the weight function
\(w(I)=\beta(I)\cdot|I\cap q|\).
The only missing details are, for each $P \in \mathcal{P}(q)$,
how to compute the piece weight
\(\operatorname{W}_{\beta}(P,q)=\sum_{I\in P}\beta(I)\cdot|I\cap q|\), and how to sample intervals from piece $P$ with probability proportional to $w(I)$.

For canonical pieces, the piece setup is relatively easy.
By the query-containment property (Section~\ref{sec:query-decomposition}),
each interval $I$ in a canonical piece is fully contained in $q$.
As a result, $|I \cap q| = |I|$ and the weight
\(\beta(I)\cdot|I|\) is independent of the query $q$.
Therefore, we can adopt our sampling structure for $\alpha$-only case proposed in Section~\ref{sec:fixed_weight_component} with respect to weights $\beta(I) \cdot |I|$.

The challenging case is to handle the {\em boundary pieces}, whose intervals may partially overlap \(q\). Figure~\ref{fig:interval_bucket} shows the case \(q_r<c_v\), where the boundary piece is the overlapping prefix \(P=L_v^\ell[1{:}4]\). Its four intervals overlap \(q\) by four different lengths, so they may have four different query-dependent weights. A simple setup scans the entire prefix to compute these weights and builds an alias structure on them. Across all boundary pieces, this can take \(O(|\Ov(q)|)\) time.

\extraspacing{\bf Slab decomposition.}
To overcome this challenge,
we compute
$\operatorname{W}_{\beta}(P,q)$ by partitioning the coordinate range covered
by the piece into {\em slabs} instead of scanning its intervals, where each slab is a subrange whose ends are consecutive endpoints of the intervals stored at $v$ or the key $c_v$ (see Equation~(\ref{eqn:slabs})).
Depending on the position of $q$ relative to the key $c_v$ of node $v$, there are three cases:
\begin{itemize}[leftmargin = *]
\item {\em Left One-Sided} case: both endpoints of $q$ are on the left of $c_v$, namely, $q_r \le c_v$;
\item {\em Right One-Sided} case: both endpoints of $q$ are on the right of $c_v$, namely, $q_\ell \ge c_v$;
\item {\em Straddling} case: $q_\ell < c_v < q_r$.
\end{itemize}
The left and right one-sided cases are symmetric.
A straddling query splits into a left one-sided query $q^-=[q_\ell,c_v]$ and a right one-sided query $q^+=[c_v,q_r]$.
Since every interval in $P$ contains $c_v$,
$\operatorname{W}_{\beta}(P,q)=\operatorname{W}_{\beta}(P,q^-)+\operatorname{W}_{\beta}(P,q^+)$.
Therefore, it suffices to discuss the left one-sided case.

Consider a node $v$. The in-node array $L_v^\ell$ lists the intervals of $\sigma_v$ in nondecreasing order of their left endpoints.
Let $m_v = |\sigma_v|$ be the number of these intervals and
$s_1\le\cdots\le s_{m_v}$ their left endpoints. Each interval contains $c_v$, so it starts at its left endpoint $s_i$ and extends at least to $c_v$.
Together with $c_v$, the left endpoints (the {\em split points}) partition the range $[s_1,c_v]$ into $m_v$ {\em slabs} (Figure~\ref{fig:interval_bucket}):
\myeqn{
    \Gamma_i=[s_i,s_{i+1})\ \ (1\le i<m_v)
    \qquad \text{and} \qquad
    \Gamma_{m_v}=[s_{m_v},c_v]. \label{eqn:slabs}
}
An interval {\em crosses} a slab $\Gamma_i$ if it fully covers $\Gamma_i$. Slabs have two key properties.
\myitems{
    \item {\bf\em Cross-or-miss property.} Each interval of $\sigma_v$ either
    crosses a slab or is disjoint from it{, because its left endpoint is a split point and its right endpoint is at least $c_v$.
    Since $L_v^\ell[j]$ covers $[s_j,c_v]$, it crosses $\Gamma_i$ {\em if and only if} $j \le i$.
    Thus, the crossing intervals form exactly the prefix $L_v^\ell[1{:}i]$.}

    \item {\bf\em Uniform overlap-length property.} Consider a slab $\Gamma_i$ and a query $q$; let $q\cap\Gamma_i$ be the part of $q$ lying in
    $\Gamma_i$.
    Every interval crossing $\Gamma_i$ fully covers $\Gamma_i$,
    and hence fully covers $q\cap\Gamma_i$.
    Within $\Gamma_i$, every crossing interval
    overlaps $q$ by the same length $|q\cap\Gamma_i|$.
    }
These two properties allow us to decompose the weight $\operatorname{W}_{\beta}(P,q)$ into {\em slab contributions}.
For each slab $\Gamma_i$, define its {\em slab weight} as the total
$\beta$-value of the intervals crossing $\Gamma_i$:
\vspace{-1mm}
\begin{small}
\myeqn{
    \beta_i=\sum_{I\text{ crosses }\Gamma_i}\beta(I)
          =\sum_{h=1}^{i}\beta(L_v^\ell[h]). \label{eqn:cumulative_beta}
}
\end{small}
\vspace{-2mm}

{The {\em contribution} of $\Gamma_i$ is the part of $\operatorname{W}_{\beta}(P,q)$ inside $\Gamma_i$, namely, $\sum_{I\text{ crosses }\Gamma_i}\beta(I)\cdot|I\cap q\cap\Gamma_i|$. By the uniform overlap-length property, it equals}

\vspace{-3mm}
\begin{small}
\myeqn{
    \operatorname{con}(\Gamma_i) = |q\cap\Gamma_i|\cdot\beta_i. \label{eqn:contribution}
}
\end{small}
\vspace{-3mm}

\noindent
Every interval $I\in P$ overlaps $q$ only inside the slabs it crosses, and
its overlap length in such a slab $\Gamma_i$ is $|q\cap\Gamma_i|$.
Summing the contributions over all slabs recovers the total weight of $P$:
\vspace{-1mm}
\begin{small}
\myeqn{
  \operatorname{W}_{\beta}(P,q)= \sum_{I\in P}|q\cap I|\cdot \beta(I) = \sum_{i=1}^{m_v}\operatorname{con}(\Gamma_i).
  \label{eqn:slab_decomposition-1}
}
\end{small}
\vspace{-1mm}

\vspace{1mm}
\noindent \textit{\textbf{Example.}
Consider the boundary piece $P=L_v^\ell[1{:}4]$ in Figure~\ref{fig:interval_bucket}, and let $(s_1,\ldots,s_5)=(0,2,4,6,8)$, $c_v=10$, and $q=[1,7]$.
Suppose the $\beta$-values of $L_v^\ell[1],\ldots,L_v^\ell[5]$ are $(1,2,1,1,1)$, so the slab weights are $(\beta_1,\ldots,\beta_5)=(1,3,4,5,6)$.
The query clips $\Gamma_1$ and $\Gamma_4$ to length~$1$, covers $\Gamma_2$ and $\Gamma_3$ of length~$2$ in full, and misses $\Gamma_5$.
Hence, $\operatorname{W}_\beta(P,q)=1\cdot1+2\cdot3+2\cdot4+1\cdot5=20$.
\qed}

\par\ifdim\dimexpr\pagegoal-\pagetotal\relax<8\baselineskip\filbreak\fi
For simplicity, we define a {\em conceptual} slab $\Gamma_0 = (-\infty, s_1)$ whose slab weight is $\beta_0 = 0$ and hence, its slab contribution is always $0$.
Let $\Gamma_a$ and $\Gamma_b$ be the leftmost and rightmost slabs that $q$
intersects.
If $q_r<s_1$, then $a=b=0$ and $\operatorname{W}_{\beta}(P,q)=0$. If $q_\ell<s_1\le q_r$, then $a=0$.
If $a=b$, then this slab alone contributes $|q\cap\Gamma_a|\cdot\beta_a$.
Otherwise, every slab $\Gamma_i$ with $a<i<b$ is fully covered by $q$, so $|q\cap\Gamma_i|=|\Gamma_i|$.
Thus, in this case, Equation~\eqref{eqn:slab_decomposition-1}
can be computed as
\vspace{-1mm}
\begin{small}
\myeqn{
  \operatorname{W}_{\beta}(P,q)= |\Gamma_a \cap q| \cdot \beta_a + \sum_{i=a+1}^{b-1}|\Gamma_i|\cdot\beta_i + |\Gamma_b \cap q| \cdot \beta_b.
  \label{eqn:slab_decomposition-2}
}
\end{small}

\noindent
Equation~\eqref{eqn:slab_decomposition-2} shows that
$\operatorname{W}_{\beta}(P,q)$
can be computed by at most two individual slabs
with query-dependent contributions and a slab range sum of query-independent
weights.
This motivates us to
construct data structures at the slab level as we discuss next.

\extraspacing{\bf Handling a boundary piece $P$.}
We start with computing $\operatorname{W}_{\beta}(P, q)$ by the above
slab decomposition.
Specifically, given a query $q = [q_\ell, q_r]$, we first compute $\Gamma_a$ and $\Gamma_b$ with either binary search on $s_1, \ldots, s_{m_v}$ or the compact representation of $P$ where the predecessors of $q_\ell$ and $q_r$ in the in-node arrays of $v$ are known.

\begin{itemize}[leftmargin = *]
\item If $a = b = 0$, $\operatorname{W}_{\beta}(P, q) = 0$.
\item If $a = b > 0$, then $q$ is fully inside slab $\Gamma_a$, and
$|q \cap \Gamma_a| = |q| = q_r - q_\ell$.
Thus, $\operatorname{W}_{\beta}(P, q) = |q \cap \Gamma_a| \cdot \beta_a $ can be computed.
\item If $0 \le a < b$, the overlap lengths of $\Gamma_a$ and $\Gamma_b$ with $q$ can be computed by the coordinates and hence, their slab contributions.
And $\sum_{i=a+1}^{b-1}|\Gamma_i|\cdot\beta_i$ can be computed
by a range sum on the slabs with query-independent weights $|\Gamma_i| \cdot \beta_i$.
As discussed earlier, such range sum can be computed
with the pre-computed prefix sums.
Therefore, $\operatorname{W}_{\beta}(P, q)$ can be computed by Equation~\eqref{eqn:slab_decomposition-2}.
\end{itemize}

Next, we demonstrate how to sample an interval from $P$.
Unlike the $\alpha$-only case, we sample an interval from $P$ by slabs.
Specifically,
we first generate a random value to decide which of these three parts a slab should be sampled from: $\Gamma_a$, $\Gamma_b$ and $\Gamma_{a+1}, \ldots, \Gamma_{b-1}$ with probability proportional to
$\operatorname{con}(\Gamma_a)$, $\operatorname{con}(\Gamma_b)$ and
$\sum_{i=a+1}^{b-1}|\Gamma_i|\cdot\beta_i$, respectively.
If the third part is selected,
we further perform an array range sampling query on the slabs with
query-independent weights
$|\Gamma_i| \cdot \beta_i$.
Once a slab $\Gamma_i$ is sampled,
we then sample an interval $I$ from its crossing intervals with probability
proportional to $\beta(I)$.
The intervals crossing $\Gamma_i$ form the prefix $L_v^\ell[1{:}i]$.
To sample $I$ from $\Gamma_i$, we run an array range sampling query on this prefix with weights $\beta(I)$.

The correctness of the overall probability of an interval $I$ being sampled from $P$ can be seen by the fact that
$I$ can be sampled via any slab that it crosses; and
since the crossing intervals of $\Gamma_i$ have total
$\beta$-value $\beta_i$, through slab $\Gamma_i$ interval $I$ is picked
with probability

\vspace{-1mm}
\begin{small}
\[
    \frac{|q\cap\Gamma_i|\cdot\beta_i}{\operatorname{W}_{\beta}(P,q)}
    \cdot
    \frac{\beta(I)}{\beta_i}
    =
    \frac{|q\cap\Gamma_i|\cdot\beta(I)}{\operatorname{W}_{\beta}(P,q)}.
\]
\end{small}
\vspace{-1mm}

\noindent

Summing over the slabs that $I$ crosses, the lengths $|q\cap\Gamma_i|$ add up to $|I\cap q|$, thus $I$ is returned with probability $\beta(I)\cdot|I\cap q|/\operatorname{W}_{\beta}(P,q)$, exactly as required. A formal proof of the correctness can be found in Appendix~\ref{app:linear_overlap_details}.

\vspace{1mm}
\noindent \textit{\textbf{Example (continued).}
For the piece $P$ above, the sampler first selects $\Gamma_1$, $\Gamma_4$, or the slab range $\{\Gamma_2,\Gamma_3\}$ with probabilities $\frac{1}{20}$, $\frac{5}{20}$, and $\frac{14}{20}$, respectively.
Within the range, it selects $\Gamma_2$ or $\Gamma_3$ with probabilities $\frac{6}{14}$ and $\frac{8}{14}$.
Consider $I=L_v^\ell[3]$, which overlaps $q$ inside $\Gamma_3$ and $\Gamma_4$.
Once $\Gamma_3$ or $\Gamma_4$ is selected, $I$ is drawn from its crossing prefix with probability $\beta(I)/\beta_3=\frac{1}{4}$ or $\beta(I)/\beta_4=\frac{1}{5}$.
Hence, $I$ is returned with probability $\frac{14}{20}\cdot\frac{8}{14}\cdot\frac{1}{4}+\frac{5}{20}\cdot\frac{1}{5}=\frac{3}{20}$, which equals $\beta(I)\cdot|I\cap q|/\operatorname{W}_\beta(P,q)$.
\qed}

\vspace{-1mm}
\par\ifdim\dimexpr\pagegoal-\pagetotal\relax<8\baselineskip\filbreak\fi
\subsection{Data Structure and Query Algorithm}
\label{sec:overlap:component}
\label{sec:overlap:structure}

We now implement the two-step framework for the weight \(w(I)=\beta(I)\cdot|I\cap q|\).

\extraspacing{\bf Data structure.}
In addition to the interval tree $\T$ and the compact representation,
we further construct these data structures:
\begin{itemize}[leftmargin = *]
   \item for canonical pieces, the $\alpha$-only structure of Section~\ref{sec:fixed_weight_component} with weights $\beta(I) \cdot |I|$;
   \item for each node $v \in \T$, the following structures for boundary pieces in the left one-sided case:
   \begin{itemize}
       \item the {\em slab array} for $L_v^\ell$ with weight $\beta_i$, length $|\Gamma_i|$, and full-cover contribution $|\Gamma_i| \cdot \beta_i$ per slab $\Gamma_i$;
       \item an array range sampler (Lemma~\ref{lmm:range-sampling}) on this array to sample a slab from $\Gamma_{a+1}, \ldots, \Gamma_{b-1}$;
       \item prefix sums of $|\Gamma_i| \cdot \beta_i$ on the slab array to compute the range sum $\sum_{i = a +1} ^{b-1}|\Gamma_i| \cdot \beta_i$;
       \item an array range sampling structure on \(L_v^\ell\) with weights \(\beta(I)\), used to sample from the intervals
       forming the prefix \(L_v^\ell[1{:}i]\), which is the set of the intervals crossing a selected slab $\Gamma_i$;
   \end{itemize}
   \item for each node $v \in \T$, build the data structures for the right one-sided case symmetric to those for the left one-sided case;
\end{itemize}

\extraspacing{\bf Query algorithm.}
The query algorithm follows Algorithm~\ref{alg:query_template}.
For each piece $P \in \mathcal{P}(q)$, we compute $\operatorname{W}_{\beta}(P, q)$ and sample from $P$ with probability proportional to $\beta(I) \cdot |I \cap q|$ as follows:
\begin{itemize}[leftmargin = *]
\item if $P$ is a canonical piece,
both the computation of the weight $\operatorname{W}_{\beta}(P, q)$$ = \sum_{I \in P} \beta(I) \cdot |I|$ and
interval sampling from $P$ are handled by the $\alpha$-only structure with respect to weights $\beta(I) \cdot |I|$. The details have been discussed in Section~\ref{sec:fixed_weight_component}.

\item if $P$ is a boundary piece,
both the piece weight computation and interval sampling for the left one-sided case
have been described in Section~\ref{sec:overlap:overview}.
The right one-sided case is symmetric. For a straddling query, we split \(q\) into \(q^-=[q_\ell,c_v]\) and \(q^+=[c_v,q_r]\). We compute the two one-sided contributions \(\operatorname{W}_\beta(P,q^-)\) and \(\operatorname{W}_\beta(P,q^+)\), choose a positive-contribution side with probability proportional to its contribution, and then invoke the corresponding one-sided sampler.

\end{itemize}

\extraspacing{\bf Analysis.}
The structure uses \(O(n)\) space. Regarding the query time, computing \(\mathcal P(q)\) takes \(O(\log^2 n)\) time (Lemma~\ref{lmm:range_candidate_decomposition}).
For each boundary piece $P$, we locate the end slabs $\Gamma_a$ and $\Gamma_b$ and compute its weight using the precomputed prefix sums, as described in Section~\ref{sec:overlap:overview}. Over all boundary pieces, these operations take $O(\log^2 n)$ time.
To sample an interval from $P$, we make at most one random choice between $q^-$ and $q^+$ in the straddling case, at most one random choice among the three slab groups $\Gamma_a$, $\Gamma_b$ and $\Gamma_{a+1}, \ldots, \Gamma_{b-1}$, at most one array range sampling query on the slabs, and one on either $L_v^\ell$ or $L_v^r$. Each of these steps can be performed in $O(1)$ time, so drawing $t_P$ samples from a boundary piece $P$ takes $O(t_P)$ time. By the $\alpha$-only structure, drawing $t_P$ samples from a canonical piece $P$ also takes $O(t_P)$ time. Since $\sum_{P\in\mathcal P(q)} t_P=t$, the query time is $O(\log^2 n + t)$.

\begin{theorem}[$\beta$-Only IOAS Sampler]
\label{thm:overlap_component}
There is a data structure of \(O(n)\) space that, given a query interval
\(q\) and an integer \(t\ge1\), returns \(t\) independent samples from
\(\Ov(q)\) in \(O(\log^2 n+t)\) time, drawing each interval \(I\) with
probability \(\beta(I)\cdot|I\cap q|/\operatorname{W}_{\beta}(q)\).
\end{theorem}

\vspace{-2mm}
\section{The Full IOAS Sampler}
\label{sec:full_ioas}
\label{sec:overlap:full}

Sections~\ref{sec:fixed_weight_component} and~\ref{sec:overlap_component} build the \(\alpha\)-only and \(\beta\)-only IOAS samplers using the theoretical range sampler of Lemma~\ref{lmm:range-sampling}.
We combine them for full IOAS (Section~\ref{sec:full:combine}), then replace the sampler of Lemma~\ref{lmm:range-sampling} with two simpler array-sampling primitives for a practical IOAS sampler (Section~\ref{sec:full:practical}).

\vspace{-2mm}
\par\ifdim\dimexpr\pagegoal-\pagetotal\relax<8\baselineskip\filbreak\fi
\subsection{Combining the Two Samplers}
\label{sec:full:combine}

The overlap-aware weight
\(\operatorname{w}(I,q)=\alpha(I)+\beta(I)\cdot|I\cap q|\) is the sum of a
query-independent term \(\alpha(I)\) and an overlap-aware term
\(\beta(I)\cdot|I\cap q|\). Accordingly, its total weight over \(\Ov(q)\)
is
\begin{small}
\myeqn{
\operatorname{W}(q)=\operatorname{W}_{\alpha}(q)+\operatorname{W}_{\beta}(q),
}
\end{small}
where \(\operatorname{W}_{\alpha}(q)=\sum_{I\in\Ov(q)}\alpha(I)\) and
\(\operatorname{W}_{\beta}(q)=\sum_{I\in\Ov(q)}\beta(I)\cdot|I\cap q|\).

Suppose first that both totals $\operatorname{W}_{\alpha}(q)$ and $\operatorname{W}_{\beta}(q)$ are positive. To draw one IOAS sample, we
combine the two samplers as follows:
\myitems{
    \item choose the \(\alpha\)-only or \(\beta\)-only sampler with respective probabilities
    \(\operatorname{W}_{\alpha}(q)/\operatorname{W}(q)\) and \(\operatorname{W}_{\beta}(q)/\operatorname{W}(q)\);
    \item invoke the selected sampler once and return the interval it draws.
}
The \(\alpha\)-only sampler returns \(I\) with probability
\(\alpha(I)/\operatorname{W}_{\alpha}(q)\), whereas the \(\beta\)-only
sampler returns it with probability
\(\beta(I)\cdot|I\cap q|/\operatorname{W}_{\beta}(q)\). Thus, the
probability of returning \(I\), summed over the two possible sampler
selections, is
\begin{small}
\myeqn{
\frac{\operatorname{W}_{\alpha}(q)}{\operatorname{W}(q)}
\cdot\frac{\alpha(I)}{\operatorname{W}_{\alpha}(q)}
+\frac{\operatorname{W}_{\beta}(q)}{\operatorname{W}(q)}
\cdot\frac{\beta(I)\cdot|I\cap q|}{\operatorname{W}_{\beta}(q)}
=\frac{\operatorname{w}(I,q)}{\operatorname{W}(q)}. \nn
}
\end{small}
If either $\operatorname{W}_{\alpha}(q)$ or $\operatorname{W}_{\beta}(q)$ is zero, simply invoke the other sampler.

\vspace{1mm}
\noindent \textit{\textbf{Example.}
For the boundary piece $P=L_v^\ell[1{:}4]$ and the interval $I=L_v^\ell[3]$ in Figure~\ref{fig:interval_bucket}, the examples in Section~\ref{sec:overlap:overview} give $\operatorname{W}_\beta(P,q)=20$ and $\beta(I)\cdot|I\cap q|=3$.
Suppose $\alpha(J)=1$ for every $J\in P$, so $\operatorname{W}_\alpha(P)=4$ and $\operatorname{w}(I,q)=1+3=4$.
Through the $\alpha$-only and $\beta$-only samplers, $I$ is returned with probabilities $(4/\operatorname{W}(q))\cdot(1/4)=1/\operatorname{W}(q)$ and $(20/\operatorname{W}(q))\cdot(3/20)=3/\operatorname{W}(q)$, respectively.
Hence, $I$ is returned with probability $4/\operatorname{W}(q)=\operatorname{w}(I,q)/\operatorname{W}(q)$.
\qed}

For a query requesting \(t\) samples, we batch these draws so that each
sampler performs the corresponding variant (either $\alpha$-only or $\beta$-only) of the IOAS query only once.
We independently select a sampler
\(t\) times using the probabilities above, forming a sequence of
length \(t\), and let \(t_\alpha\) and
\(t_\beta\) be the resulting selection counts. We then ask the
\(\alpha\)-only and \(\beta\)-only samplers for \(t_\alpha\) and
\(t_\beta\) samples, respectively, and replace each sampler's
occurrences in the sequence by its outputs, one each; the resulting
sequence of \(t\) intervals is returned. This batched procedure has the
same distribution as performing the two-step draw independently \(t\)
times.

The two sampler structures each use \(O(n)\) space and answer a query in
\(O(\log^2 n+t)\) time (Theorems~\ref{thm:fixed_weight_irs}
and~\ref{thm:overlap_component}). Their union therefore uses \(O(n)\)
space. The two query setups take \(O(\log^2 n)\) time in total, while the
sampler selections, the two batched draws, and the replacement take
\(O(t)\) time because \(t_\alpha+t_\beta=t\). Hence, we have established our main result:

\begin{theorem}[Full IOAS Sampler]
\label{thm:linear_overlap_relevance_irs}
For a set of \(n\) data intervals with \(\alpha\)- and \(\beta\)-values,
there is an IOAS data structure of \(O(n)\) space that, given a query
interval \(q\) and an integer \(t\ge1\), returns \(t\) independent samples
from \(\Ov(q)\) in \(O(\log^2 n+t)\) time, drawing each interval
\(I\in\Ov(q)\) with probability
\(\operatorname{w}(I,q)/\operatorname{W}(q)\).
\end{theorem}

\noindent{\bf Supported relevance score functions.}
Bouros and Mamoulis~\cite{bm25} measure the relevance of an interval $I$ to a query $q$ using its overlap length $|I\cap q|$ or one of three normalized variants: (i) $\frac{|I\cap q|}{|I|}$, (ii) $\frac{|I\cap q|}{|q|}$, and (iii) $\frac{|I\cap q|}{|I\cup q|}$. Setting $\alpha(I)=0$ and $\beta(I)=1$ yields the overlap length $|I\cap q|$ as the sampling weight. More generally, our samplers support two classes of normalization factors for this weight.
\begin{itemize}[leftmargin = *]
\item \emph{Query-independent factors.} A factor that is independent of $q$ can be incorporated into $\beta(I)$ during preprocessing. For example, setting $\alpha(I) = 0$ and $\beta(I)=1/|I|$ yields variant (i).
\item \emph{Factors common to all intervals.} Dividing all weights by the same positive factor leaves the sampling distribution unchanged. Thus, variant (ii), which divides each overlap length by $|q|$, induces the same distribution as $|I\cap q|$.
\end{itemize}
The normalization factor $|I\cup q|$ in variant (iii), however, depends on both $I$ and $q$ and can vary across intervals for the same query. It therefore falls outside these two classes.
Moreover, our samplers require the overlap length $|I\cap q|$ to appear linearly in the weight $\alpha(I)+\beta(I)\cdot|I\cap q|$, because Equation~(\ref{eqn:slab_decomposition-1}) splits the overlap length of each interval over the slabs that the interval crosses. Weights such as $\alpha(I)+\beta(I)\cdot|I\cap q|^2$ are thus not supported and left for future work.

\subsection{A Practical IOAS Sampler}
\label{sec:full:practical}

Theorem~\ref{thm:linear_overlap_relevance_irs} uses the array range sampler of Afshani and Wei~\cite{aw17} (Lemma~\ref{lmm:range-sampling}) as a building block. However, this sampler packs multiple auxiliary structures into a single word, potentially exceeding the size of a standard machine word, and may incur large hidden constants. As such, this sampler is of greater theoretical than practical interest. We therefore use it solely for our best theoretical bound, while our experiments use the more practical variant below.

\extraspacing{\bf Practical array samplers.}
This variant uses two static array samplers, each requiring \(O(m)\) space for an array \(\mathcal A\) of \(m\) weighted items.
The first, the practical range sampler of Tao~\cite{t22} and Zhang et al.~\cite{zjw23}, draws \(s\) independent weighted samples from any subarray \(\mathcal A[\ell{:}r]\) in \(O(\log m+s)\) time.

Our second primitive is a new {\em prefix sampler}. A prefix-sampling query
specifies an index \(r\) and a sample size \(s\), and returns \(s\)
independent samples from \(\mathcal A[1{:}r]\), drawing each item with
probability proportional to its weight. Our structure uses \(O(m)\) space
and answers the query in \(O(s\cdot\log\log m)\) time. We give complete proofs for both array samplers in Appendix~\ref{app:array-sampling}.

\extraspacing{\bf Using the two samplers.}
We replace every use of Lemma~\ref{lmm:range-sampling} by the practical
range sampler, except for the interval-level draw from a boundary piece in
the \(\beta\)-only sampler. Thus, the practical range sampler serves the
global array \(A_\T\), the in-node arrays in the \(\alpha\)-only sampler,
and the slab arrays in the \(\beta\)-only sampler.

The exception occurs after the \(\beta\)-only sampler selects a slab
\(\Gamma_i\) of a boundary piece. It must then draw a crossing interval
from the prefix \(L_v^\ell[1{:}i]\), or symmetrically from a prefix
of \(L_v^r\). Different sampled slabs can yield different prefix endpoints,
so these interval-level draws cannot in general be combined into one array range
query.
Using the practical range sampler for each draw would cost \(O(\log n)\) per sample.
Our prefix sampler reduces this to \(O(\log\log n)\).

\extraspacing{\bf Analysis.}
The bounds now follow directly from the query profiles established in
Sections~\ref{sec:fixed_weight_component} and~\ref{sec:overlap:component}.
The auxiliary structures remain linear in arrays of total length \(O(n)\),
so the space remains \(O(n)\). The piece decomposition still takes \(O(\log^2 n)\)
time. Across the two samplers, the \(O(\log n)\) batched array range sampling
queries at the piece and slab levels, whose requested sample sizes total
\(O(t)\), now take \(O(\log^2 n+t)\) time. At most \(t\) interval-level
prefix queries take \(O(t\cdot\log\log n)\) time.
Therefore, the overall query time is
\(O(\log^2 n+t\cdot\log\log n)\).

\begin{theorem}[Practical IOAS Sampler]
\label{thm:practical_ioas}
There is an IOAS data structure of \(O(n)\) space that, given a query
interval \(q\) and an integer \(t\ge1\), returns \(t\) independent samples
in \(O(\log^2 n+t\cdot\log\log n)\) time, drawing each
interval \(I\in\Ov(q)\) with probability
\(\operatorname{w}(I,q)/\operatorname{W}(q)\).
\end{theorem}

\vspace{-2mm}
\section{Supporting Dynamic Updates}
\label{sec:dynamic}

The static IOAS sampler developed above uses an interval tree to produce the
piece decomposition and array range sampling structures to draw weighted
samples from subarrays. To support interval insertions and deletions, we make
both parts dynamic.

For the interval tree, an update changes the set \(\sigma_v\) stored at a node and may create or remove tree nodes, so the interval tree can become imbalanced. We maintain the interval tree by the standard weight
balancing technique~\cite{nr73,o83}, with the balance measured by the number of
intervals in each subtree.
After an update,
we rebuild the subtree rooted at the highest imbalanced node, if one exists,
together with its auxiliary structures. This periodic rebuilding keeps the interval tree balanced, so its height remains \(O(\log n)\).

To illustrate how to maintain the array range sampling structures in our full IOAS sampler,
we first summarize the roles of them:
\myitems{
    \item Each canonical piece is a subarray of the global array \(A_\T\).
    For range sums and range sampling on this array, the \(\alpha\)-only and \(\beta\)-only samplers use weights \(\alpha(I)\) and \(\beta(I)\cdot|I|\), respectively.

    \item The in-node arrays \(L_v^\ell\) and \(L_v^r\) represent boundary
    pieces as prefixes. In the \(\alpha\)-only sampler, range sums and range
    sampling on these arrays use weight \(\alpha(I)\). In the
    \(\beta\)-only sampler, range sampling under weight \(\beta(I)\)
    draws a crossing interval from a prefix after a slab is selected.

    \item In the slab decomposition for boundary pieces, each slab
    \(\Gamma_i\) has a slab weight \(\beta_i\). Range sums and range sampling
    on the slab array adopt weights
    \(|\Gamma_i|\cdot\beta_i\) to compute the total weight of a fully covered run
    of slabs and to select a slab from that run.
}
All the above operations are performed on contiguous ranges,
either to compute a total
weight or to draw a weighted sample.
Under updates, the structures must maintain
the sorted order
under insertions and deletions.
The range sampling structure on slab arrays needs one additional operation. Inserting or deleting an interval may
create or remove a split point and change the slab weights \(\beta_i\) by the
same amount over a consecutive range of slabs. The corresponding sampling
weights \(|\Gamma_i|\cdot\beta_i\) must then be updated.

These requirements can be achieved by the following dynamic primitive. Let \(X\) be a
set of items  (which could be either intervals or slabs) and let \(m=|X|\) be its current size. Each item has a real-valued
{\em search key}, which specifies its position in the order to be maintained, and a
nonnegative sampling weight (different items may have the same search key).
The structure needs to support item insertions and deletions and, for any search-key
range \([x_1,x_2]\), the following operations:
\myitems{
    \item {\em Range sum:} return the total weight of the items
    whose search keys fall in \([x_1,x_2]\).

    \item {\em Range sampling:} draw an independent weighted sample from items with search keys in \([x_1,x_2]\).

    \item {\em Range update:} assign each item with a search key in \([x_1,x_2]\) a new nonnegative weight.
}

We provide a practical solution to this problem, called the {\em
dynamic tree sampler}, in Appendix~\ref{app:tree:canonical}.
It supports insertions, deletions, range-sum queries, and
range-sampling queries in \(O(\log m)\) time. The range update operation takes
\(O(s+\log m)\) time, where \(s\) is the number of items in the query range.
Using this tree sampler, we extend the static IOAS sampler to support updates.
Appendix~\ref{app:dynamic-updates} gives the complete
structure and its update and query algorithms. The resulting
structure uses \(O(n)\) space and answers an IOAS query in
\(O(\log^2 n+t\cdot\log n)\) time. Compared with the static sampler of
Theorem~\ref{thm:practical_ioas}, the per-sample cost increases from
\(O(\log\log n)\) to \(O(\log n)\).
While the update cost can be as expensive as $O(n\log n)$ in the worst case due to slab weight updates and subtree rebuilding,
the experiments in
Section~\ref{sec:experiments} show that our structure supports
updates efficiently on real-world datasets.

\setlength{\floatsep}{12pt plus 1pt minus 1pt}
\setlength{\dblfloatsep}{12pt plus 1pt minus 1pt}
\setlength{\textfloatsep}{6pt plus 1pt minus 1pt}
\setlength{\dbltextfloatsep}{6pt plus 1pt minus 1pt}
\setlength{\intextsep}{10pt plus 1pt minus 1pt}
\captionsetup[figure]{position=bottom,skip=4pt}
\captionsetup[table]{position=top,skip=4pt}

\suppressfloats[t]%
\begin{table}[t]
    \centering
    \setlength{\parskip}{0pt}
    \small
    \caption{Dataset statistics: interval count \(n\), domain span \(U\), and normalized average interval length \(\overline{|I|}/U\).}
    \label{tab:dataset_stats}
    \begin{tabular*}{0.7\columnwidth}
        {@{\extracolsep{\fill}}lrrr@{}}
        \toprule
        Dataset &
        \multicolumn{1}{c}{\(n\)} &
        \multicolumn{1}{c}{\(U\)} &
        \multicolumn{1}{c}{\(\overline{|I|}/U\)} \\
        \midrule
        \textsc{WebKit} &
        2,151,843   &
        484,566,497 &
        0.039915 \\
        \textsc{Books}  &
        2,295,260   &
        31,507,200  &
        0.070395 \\
        \textsc{BTC}    &
        2,538,921   &
        6,876,400   &
        0.000333 \\
        \textsc{Renfe}  &
        38,753,060  &
        52,163,412  &
        0.000192 \\
        \textsc{Taxis}  &
        170,099,643 &
        31,684,838  &
        0.000023 \\
        \bottomrule
    \end{tabular*}
\end{table}

\section{Experiments}
\label{sec:experiments}

This section evaluates the performance of our static and fully dynamic IOAS structures against baseline methods.
We also evaluate weighted IRS and the benefit of avoiding boundary-piece scans.

\subsection{Experimental Setup}
\label{sec:experiment-settings}

All experiments were conducted on a machine with an Intel Xeon Gold 6430 processor, 256\,GB of memory, and Ubuntu 22.04.5 LTS. Each method used a single thread. All implementations were written in C++ and compiled with
\texttt{g++} using the \texttt{-O3} optimization flag.
Our source code is available at \codelink.

\par\ifdim\dimexpr\pagegoal-\pagetotal\relax<8\baselineskip\filbreak\fi
\extraspacing{\bf Datasets.}
We use five real-world datasets, summarized in
Table~\ref{tab:dataset_stats}. \textsc{Books}~\cite{a24} records book-loan
periods from the Aarhus city libraries in 2013. \textsc{BTC}~\cite{bm25}
contains historical Bitcoin price ranges, with the daily low and high
prices used as interval endpoints. \textsc{Renfe}~\cite{a26firas} contains
Spanish railway trips, represented by their departure and arrival times.
\textsc{Taxis}~\cite{bm25} contains New York City yellow-taxi trips from
2009, represented by their pickup and drop-off times.
\textsc{WebKit}~\cite{cbm22} contains file-history records reconstructed
from the public WebKit Git history over 2001--2016, where each interval
denotes a period during which a file path remained unchanged.
We discard records with \(I.\ell \ge I.r\) and translate each dataset's
endpoints so that its domain is \([0,U]\), where the domain span \(U\) is
the difference between the largest and smallest endpoint.
We first compare our full IOAS sampler with the competing methods across all five datasets.
The other experiments are conducted on \textsc{Books}, which has a high overlap density, and on \textsc{Renfe} and \textsc{Taxis}, the two largest datasets.

\extraspacing{\bf Competing methods.}
For IOAS, we compare three methods.
\myitems{
    \item \textsc{Ours-IOAS}: our practical static structure from
    Theorem~\ref{thm:practical_ioas}.

    \item \textsc{IT-Direct}: a baseline built on our two-step sampling
    framework (Section~\ref{sec:interval_tree_candidate_discovery}), yet
    with the piece setup done in a direct way. It prebuilds a standard
    alias sampler over \(\S_v\) at every interval-tree node \(v\), so a
    canonical piece is sampled from its prebuilt sampler rather than by
    range sampling on the global array. For a boundary piece, it
    enumerates the intervals at query time and builds a temporary
    sampler. Appendix~\ref{sec:standard_irrs_sampler} gives the details.

    \item \textsc{HINT-Report}: a report-then-sample baseline built on
    the public implementation of HINT~\cite{cbm22}, a state-of-the-art
    overlap reporting index. It first reports the complete
    overlap answer, evaluates the overlap-aware weight of each reported
    interval, and samples from the resulting set.
}

For weighted IRS, we compare three methods.
\myitems{
    \item \textsc{Ours-WIRS}: our structure in Theorem~\ref{thm:fixed_weight_irs} with the practical range sampler of Section~\ref{sec:full:practical}.

    \item \textsc{AWIT}: the authors' public implementation of this state-of-the-art weighted IRS method~\cite{a24}.

    \item \textsc{Weighted-FIRAS}: a weighted variant of FIRAS~\cite{a26firas} with Tao's array range sampler~\cite{t22} (Section~\ref{sec:fixed_weight_component}).

}
For fully dynamic IOAS, we compare two methods.
\myitems{
    \item \textsc{Ours-IOAS-Dyn}: our dynamic structure from
    Section~\ref{sec:dynamic}.

    \item \textsc{HINT\(^{m}\)-Report-Dyn}: a report-then-sample baseline
    built on the public implementation of HINT\(^{m}\) with the
    \textsc{SUBS+SOPT} configuration recommended for dynamic
    workloads~\cite{cbm22}.
}

\extraspacing{\bf Workloads.}
By default, each interval is assigned an independent
\(\alpha(I)\sim\operatorname{Unif}(0,1]\), and we set
\(\beta(I)=1/|I|\). Thus, the overlap-aware term
\(\beta(I)\cdot |I\cap q|\) equals the fraction of \(I\) covered by the
query. Weighted IRS uses only the \(\alpha\)-values.

We use \(e\) to denote the query extent as a fraction of \(U\),
and \(t\) to denote the sample size. The experiments consider
\(e\in\{0.001,\allowbreak 0.003,\allowbreak 0.01,\allowbreak
0.03,\allowbreak 0.1\}\) and
\(t\in\{10,100,500,1{,}000,5{,}000,10{,}000\}\). Unless stated otherwise, the default values of \(e\) and \(t\) are \(e=0.01\) and \(t=1{,}000\). Under the default query extent, the average overlap answer size ranges from approximately \(50{,}000\) to \(1.7\) million.

For each dataset and query extent, we generate \(1{,}000\) independent
queries and reuse them across all methods. Each query is generated by
uniformly sampling a data interval, using its left endpoint as \(q_\ell\), and setting \(q_r=q_\ell+\lfloor e\cdot U\rfloor\). For each method, we report the average end-to-end query time.

\subsection{Static Performance}
\label{sec:static-performance}

\begin{figure*}[t]
    \centering
    \setlength{\parskip}{0pt}
    \includegraphics[width=\linewidth]{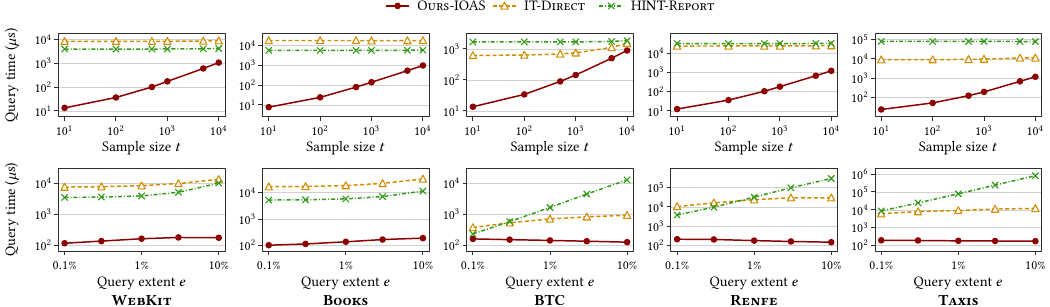}\par
    \caption{IOAS query time versus sample size \(t\) (\(e=0.01\), first row) and query extent \(e\) (\(t=1{,}000\), second row).}
    \label{fig:static-irrs}
    \Description{Ours-IOAS has the lowest query time in all ten plots. The columns show WebKit, Books, BTC, Renfe and Taxis. On logarithmic axes, its query time in microseconds rises with sample size, while IT-Direct and HINT-Report change less. As the query widens, HINT-Report slows sharply on BTC, Renfe and Taxis, while Ours-IOAS stays nearly flat or gets slightly faster.}
\end{figure*}

\noindent{\bf Effect of sample size.}
We first vary the sample size \(t\).
Figure~\ref{fig:static-irrs} (first row) shows that
\textsc{Ours-IOAS} achieves the lowest query time for every tested
sample size and dataset. At the default \(t=1{,}000\), it is
\(4.2\times\)--\(130\times\) faster than \textsc{IT-Direct} and
\(8.8\times\)--\(417\times\) faster than \textsc{HINT-Report}.
Even at \(t=10{,}000\), the speedups remain
\(1.5\times\)--\(20.4\times\) and \(1.6\times\)--\(67.2\times\),
respectively.

The relative advantage of \textsc{Ours-IOAS} decreases as $t$ increases because the two baselines incur large setup costs independent of $t$. %
\textsc{HINT-Report} reports the complete overlap answer and evaluates the weight of every reported interval before sampling.
The query time of \textsc{IT-Direct} consists of a setup cost independent of $t$ and an $O(t)$ sampling cost.
Its setup enumerates the intervals in the boundary pieces, computes their weights, and builds temporary samplers.
Since the boundary pieces can contain many intervals, the setup cost dominates on all datasets except \textsc{BTC}, whose boundary pieces are smaller.
Hence, its query time grows only slightly with $t$, which is barely visible on the logarithmic $y$-axis.

In contrast, \textsc{Ours-IOAS} computes the total weights of canonical and boundary pieces without enumerating their intervals, then draws each sample in \(O(\log\log n)\) time. Query time thus grows roughly linearly with \(t\), consistent with the \(O(\log^{2}n+t\log\log n)\) bound.

\begin{figure}[t]
    \centering
    \setlength{\parskip}{0pt}
    \includegraphics[width=84.75mm]{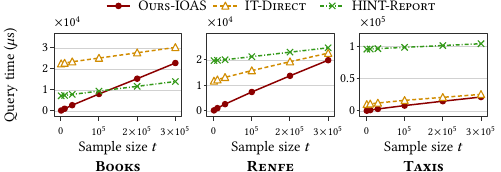}\par
    \caption{Query time for larger sample sizes on \textsc{Books}, \textsc{Renfe}, and \textsc{Taxis} with uniformly placed queries.}
    \label{fig:large-sample-placement}
    \Description{On Books, HINT-Report overtakes Ours-IOAS between 100,000 and 200,000 samples. At 300,000 samples, HINT-Report has the lowest query time and IT-Direct the highest. On Renfe and Taxis, Ours-IOAS remains fastest through 300,000 samples. All three plots show query time in microseconds on a linear scale.}
\end{figure}

We further extend the sample size to \(t=300{,}000\) on \textsc{Books}, \textsc{Renfe}, and \textsc{Taxis} with \(e=0.01\).
For this experiment, we place the left endpoints of the queries uniformly over the domain.
Unlike the default queries, which start at the left endpoints of random data intervals, these queries do not concentrate in the dense regions of the data.
Figure~\ref{fig:large-sample-placement} shows a crossover on \textsc{Books}, where \textsc{HINT-Report} overtakes \textsc{Ours-IOAS} at approximately \(t=140{,}000\) and is about \(1.6\times\) faster at \(t=300{,}000\).
This crossover is expected, because \(t=140{,}000\) is already about \(77\%\) of the average overlap answer size (approximately \(183{,}000\)). Reporting the whole answer and then sampling from it becomes competitive.
On \textsc{Renfe} and \textsc{Taxis}, whose average answer sizes are approximately \(397{,}000\) and \(1.7\) million, \textsc{Ours-IOAS} remains the fastest up to \(t=300{,}000\).

\extraspacing{\bf Effect of query extent.}
We next vary the query extent \(e\).
Figure~\ref{fig:static-irrs} (second row) shows that \textsc{Ours-IOAS} consistently has the lowest query time and is much less sensitive to \(e\) than either baseline.
At \(e=0.1\), it is
\(6.7\times\)--\(202\times\) faster than \textsc{IT-Direct} and \(59\times\)--\(4{,}800\times\) faster than \textsc{HINT-Report}.

As \(e\) increases, a query typically overlaps more intervals.
Consequently, \textsc{HINT-Report} must report a larger overlap answer
and evaluate the weight of every reported interval. \textsc{IT-Direct}
avoids reporting the complete answer, but its cost still depends on the
number of intervals contained in the boundary pieces. In contrast,
\textsc{Ours-IOAS} draws samples without enumerating the overlapping
intervals. Its query time therefore
remains relatively stable.

\begin{table*}[t]
    \centering
    \setlength{\parskip}{0pt}
    \caption{Index construction time and memory usage for IOAS (left) and weighted IRS (right).}
    \label{tab:construction-memory}

    \footnotesize
    \renewcommand{\arraystretch}{0.80}
    \setlength{\tabcolsep}{1pt}
    \begin{minipage}[c]{0.465\linewidth}
        \centering
        \begin{tabular*}{\linewidth}{@{\extracolsep{\fill}}lrrr@{\hspace{.6em}}rrr@{}}
            \toprule
            & \multicolumn{3}{c}{Construction time (s)}
            & \multicolumn{3}{c}{Memory (GB)} \\
            \cmidrule(l{.2em}r{.25em}){2-4}
            \cmidrule(l{.25em}){5-7}
            Dataset &
            \shortstack{\textsc{Ours-}\\\textsc{IOAS}} &
            \shortstack{\textsc{IT-}\\\textsc{Direct}} &
            \shortstack{\textsc{HINT-}\\\textsc{Report}} &
            \shortstack{\textsc{Ours-}\\\textsc{IOAS}} &
            \shortstack{\textsc{IT-}\\\textsc{Direct}} &
            \shortstack{\textsc{HINT-}\\\textsc{Report}} \\
            \midrule
            \textsc{WebKit} & \textbf{2.90} & 2.93 & 12.15 & 0.87 & 0.81 & \textbf{0.31} \\
            \textsc{Books}  & 1.78 & 1.93 & \textbf{1.71} & 0.39 & 0.42 & \textbf{0.22} \\
            \textsc{BTC}    & 3.98 & 6.40 & \textbf{1.36} & 0.99 & 1.32 & \textbf{0.34} \\
            \textsc{Renfe}  & 35.13 & 72.25 & \textbf{10.61} & 6.66 & 15.54 & \textbf{3.05} \\
            \textsc{Taxis}  & 252.86 & 561.55 & \textbf{49.52} & 33.73 & 95.04 & \textbf{13.03} \\
            \bottomrule
        \end{tabular*}
    \end{minipage}%
    \hfill%
    \begin{minipage}[c]{0.51\linewidth}
        \centering
        \newcommand{\wirsstrut}{\rule[-.48\normalbaselineskip]{0pt}{1.3333\normalbaselineskip}}
        \begin{tabular*}{\linewidth}{@{\extracolsep{\fill}}lrrr@{\hspace{.6em}}rrr@{}}
            \toprule
            & \multicolumn{3}{c}{Construction time (s)}
            & \multicolumn{3}{c}{Memory (GB)} \\
            \cmidrule(l{.2em}r{.25em}){2-4}
            \cmidrule(l{.25em}){5-7}
            Dataset &
            \shortstack{\textsc{Ours-}\\\textsc{WIRS}} &
            \textsc{AWIT} &
            \shortstack{\textsc{Weighted}\\\textsc{FIRAS}} &
            \shortstack{\textsc{Ours-}\\\textsc{WIRS}} &
            \textsc{AWIT} &
            \shortstack{\textsc{Weighted}\\\textsc{FIRAS}} \\
            \midrule
            \wirsstrut\textsc{Books} &
            \textbf{1.84} & 4.65 & 1.91 &
            \textbf{0.18} & 1.07 & 0.32 \\
            \wirsstrut\textsc{Renfe} &
            \textbf{38.07} & 195.28 & 38.65 &
            \textbf{3.22} & 27.50 & 5.55 \\
            \wirsstrut\textsc{Taxis} &
            304.43 & 1,446.09 & \textbf{265.21} &
            \textbf{15.96} & 142.88 & 25.79 \\
            \bottomrule
        \end{tabular*}
    \end{minipage}
\end{table*}

\extraspacing{\bf Construction time and memory.}
Table~\ref{tab:construction-memory} (left) reports the index construction
time and memory of the three methods for IOAS.
\textsc{Ours-IOAS} builds faster than \textsc{IT-Direct} on all five datasets and generally uses less memory.
The advantage grows on larger datasets. On \textsc{Taxis}, \textsc{Ours-IOAS} builds \(2.2\times\) faster and uses \(2.8\times\) less memory.
This is because \textsc{IT-Direct} stores an alias sampler for \(\mathcal{S}_v\) at each interval-tree node \(v\), duplicating intervals across samplers.

As expected, \textsc{HINT-Report} generally requires less index
construction time and memory because it maintains only an
overlap reporting index. Across the five datasets, the index
construction time of \textsc{Ours-IOAS} ranges from \(0.24\times\) to
\(5.1\times\) that of \textsc{HINT-Report}, while its index memory usage
is \(1.8\times\)--\(2.9\times\) larger. The additional structures
maintained by \textsc{Ours-IOAS} enable overlap-aware sampling
without reporting and weighting the overlap answer.

\begin{figure*}[t]
    \centering
    \setlength{\parskip}{0pt}
    \includegraphics[width=\linewidth]{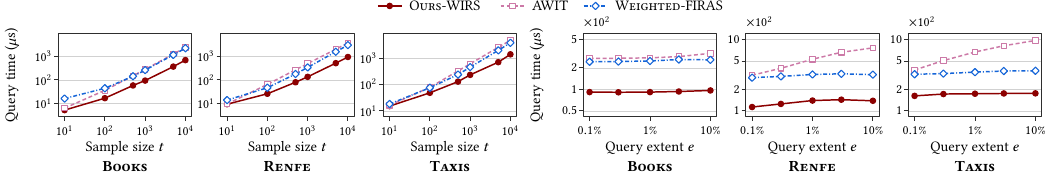}\par
    \caption{Weighted-IRS query time versus sample size \(t\) (\(e=0.01\), left) and query extent \(e\) (\(t=1{,}000\), right).}
    \label{fig:static-weighted}
    \Description{Ours-WIRS has the lowest query time in microseconds on Books, Renfe and Taxis. All three methods take longer as sample size increases. As the query widens, Ours-WIRS and Weighted-FIRAS change relatively little, while AWIT slows most on Renfe and Taxis.}
\end{figure*}

\extraspacing{\bf Weighted IRS performance.}
Figure~\ref{fig:static-weighted} compares \textsc{Ours-WIRS} with \textsc{AWIT} and \textsc{Weighted-FIRAS} on \textsc{Books}, \textsc{Renfe}, and \textsc{Taxis}.
\textsc{Ours-WIRS} achieves the lowest query time in all settings.
At the default \(t=1{,}000\), it is \(2.6\times\)--\(3.6\times\) faster than \textsc{AWIT} and \(2.0\times\)--\(2.8\times\) faster than \textsc{Weighted-FIRAS}.
As \(e\) increases, query time changes little for \textsc{Ours-WIRS} and \textsc{Weighted-FIRAS} but rises for \textsc{AWIT}.

Table~\ref{tab:construction-memory}~(right) reports construction time and memory usage.
\textsc{Ours-WIRS} is \(2.5\times\)--\(5.1\times\)
faster to construct than \textsc{AWIT}, while using
\(5.9\times\)--\(9.0\times\) less memory.
It also uses \(1.6\times\)--\(1.8\times\) less memory
than \textsc{Weighted-FIRAS}, with comparable
construction time.

\extraspacing{\bf Effect of the weight ratio.}
To study the impact of the balance between the query-independent term \(\alpha(I)\) and the overlap-aware term \(\beta(I)\cdot|I\cap q|\) on the query time, we scale the \(\alpha\)-values by a factor \(\theta\in\{0.01,0.1,1,10,100\}\), so that the weight becomes \(\operatorname{w}_\theta(I,q)=\theta\cdot\alpha(I)+|I\cap q|/|I|\), where \(\theta=1\) recovers the default weight.
As \(\theta\) increases from \(0.01\) to \(100\), the average share of the \(\alpha\)-term in the total weight rises from \(0.5\%\)--\(3.8\%\) to \(98.0\%\)--\(99.7\%\) across datasets.

\begin{figure}[t]
    \centering
    \setlength{\parskip}{0pt}
    \includegraphics[width=0.62\linewidth]{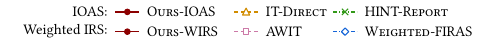}\par
    \vspace{1mm}
    \begin{subfigure}[t]{0.49\linewidth}
        \centering
        \includegraphics[width=\linewidth]{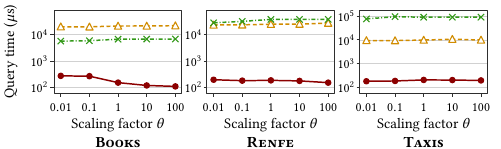}\par
        \caption{Varying the scaling factor $\theta$}
        \label{fig:alpha-beta-ratio}
    \end{subfigure}%
    \hfill%
    \begin{subfigure}[t]{0.49\linewidth}
        \centering
        \includegraphics[width=\linewidth]{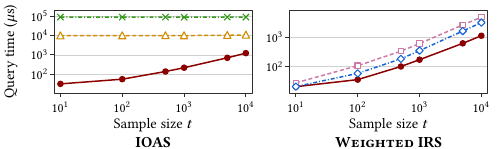}\par
        \caption{Real-world $\alpha$-values on \textsc{Taxis}}
        \label{fig:real-alpha}
    \end{subfigure}
    \caption{Query time under different weight settings.}
    \label{fig:weights}
    \Description{Panel (a) shows query time in microseconds as the scaling factor increases from 0.01 to 100. Ours-IOAS gets faster on Books and stays nearly flat on Renfe and Taxis. It beats IT-Direct and HINT-Report throughout. Panel (b) uses weights derived from Taxis fares. Across sample sizes, Ours-IOAS beats the same two baselines for IOAS, and Ours-WIRS beats AWIT and Weighted-FIRAS for weighted IRS.}
\end{figure}

Figure~\ref{fig:alpha-beta-ratio} shows that \textsc{Ours-IOAS} outperforms \textsc{IT-Direct} and \textsc{HINT-Report} at every \(\theta\).
As \(\theta\) increases, the query time of \textsc{Ours-IOAS} decreases by up to \(2.5\times\) on \textsc{Books} and changes by at most \(1.3\times\) on \textsc{Renfe} and \textsc{Taxis}.
The decrease on \textsc{Books} arises because more samples are drawn by the \(\alpha\)-only sampler, which, unlike the \(\beta\)-only sampler, does not select a slab for each sample from a boundary piece.
On \textsc{Renfe} and \textsc{Taxis}, intervals are much shorter than the query, so most samples come from canonical pieces, where the \(\beta\)-only sampler needs no slab selection.

\extraspacing{\bf Real-world \(\alpha\)-values.}
Following LIT~\cite{gpn24}, we use the trip fares in \textsc{Taxis} as real-world $\alpha$-values.
Specifically, we set $\alpha(I)=a(I)/(2\overline a)$, where $a(I)$ is the fare of $I$ and $\overline a$ is the mean fare, so that the mean is $1/2$, as for the default $\alpha$-values drawn from $\operatorname{Unif}(0,1]$.
For IOAS, we keep $\beta(I)=1/|I|$.
Figure~\ref{fig:real-alpha} shows that, as under synthetic weights, \textsc{Ours-IOAS} and \textsc{Ours-WIRS} achieve the lowest query time at every tested sample size for IOAS and weighted IRS, respectively.

\begin{figure*}[t]
    \centering
    \setlength{\parskip}{0pt}
    \includegraphics[width=\linewidth]
    {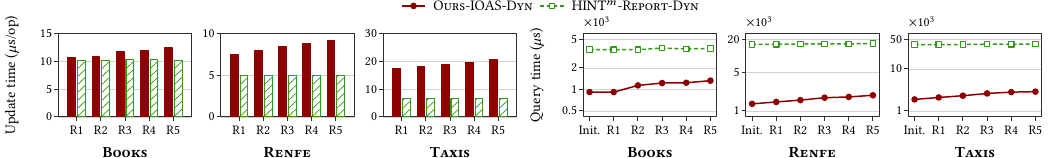}\par
    \caption{Average update time (left three) and query time (right three) under the five-round replacement workload.}
    \label{fig:dynamic-performance}
    \Description{On Books, Renfe and Taxis, Ours-IOAS-Dyn updates more slowly but answers queries faster than HINT-m-Report-Dyn. The bars show microseconds per update in each of five rounds. The lines show microseconds per query before the first update and after each round. The query-time advantage persists after all initial intervals have been replaced.}
\end{figure*}

\subsection{Fully Dynamic Performance}
\label{sec:dynamic-performance}

We evaluate \textsc{Ours-IOAS-Dyn} and
\textsc{HINT\(^{m}\)-Report-Dyn} on \textsc{Books},
\textsc{Renfe}, and \textsc{Taxis} under a five-round replacement workload. For each dataset,
we randomly divide the intervals into equally sized active and reserve
sets. In each round \(R_i\), for \(i=1,\ldots,5\), we delete a disjoint
\(20\%\) portion of the initial active set and insert the same number of
intervals from the reserve set, keeping the number of active intervals
unchanged. Consequently, after round \(R_5\), the initial active set is
completely replaced. Both methods process the same update sequence.
We report the average update time in each round and measure
query time before the updates and after every round. All queries use the
default parameters \(e=0.01\) and \(t=1{,}000\).

\extraspacing{\bf Update and query performance.}
Figure~\ref{fig:dynamic-performance} shows that
\textsc{Ours-IOAS-Dyn} incurs a
\(1.05\times\)--\(3.2\times\)
update-time overhead over \textsc{HINT\(^{m}\)-Report-Dyn}
across the three datasets.
This overhead comes from maintaining the sampling structures in addition to the interval tree.
In return, \textsc{Ours-IOAS-Dyn} has lower query
time before the updates and after every round.
It is \(2.8\times\)--\(3.9\times\) faster on
\textsc{Books},
\(8.8\times\)--\(12.2\times\) faster on
\textsc{Renfe}, and \(13.6\times\)--\(20.2\times\)
faster on \textsc{Taxis}.
After full replacement at $R_5$, \textsc{Ours-IOAS-Dyn} is still \(2.8\times\), \(8.8\times\), and \(13.6\times\) faster on \textsc{Books}, \textsc{Renfe}, and \textsc{Taxis}, respectively.

\subsection{Effect of Avoiding Boundary-Piece Scans}
\label{sec:design-study}

This subsection studies the benefit of processing boundary pieces through
the slab decomposition of Section~\ref{sec:overlap:segment}.
We compare \textsc{Ours-IOAS} with \textsc{Ours-Scan}, a variant that computes \(\beta(I)\cdot|I\cap q|\) by enumerating each boundary piece at query time.

\begin{figure}[t]
    \centering
    \setlength{\parskip}{0pt}
    \includegraphics[width=84.75mm]{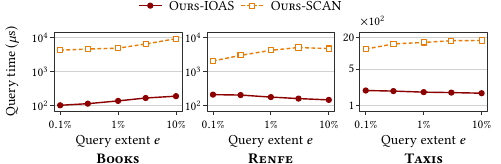}\par
    \caption{Effect of avoiding boundary-piece scans.}
    \label{fig:boundary-scan}
    \Description{With 1,000 samples per query, Ours-IOAS is faster than Ours-Scan on Books, Renfe and Taxis. As query extent grows from 0.1 to 10 percent, both methods take longer on Books. Ours-IOAS gets slightly faster on Renfe and Taxis. On all three datasets, the speedup is larger at the widest extent than at the narrowest.}
\end{figure}

Figure~\ref{fig:boundary-scan} varies the query extent \(e\) with \(t=1{,}000\).
\textsc{Ours-IOAS} is faster in every setting, and its speedup over \textsc{Ours-Scan} is higher at \(e=0.1\) than at \(e=0.001\) on all three datasets.
On \textsc{Renfe} and \textsc{Taxis}, the speedup increases from \(6.2\times\)--\(9.8\times\) to \(10.3\times\)--\(32.5\times\).
The widening gap indicates that scanning the boundary
pieces becomes more expensive as the query extent grows.
In contrast, \textsc{Ours-IOAS} computes the boundary-piece
weights from slabs rather than intervals, so its query
time remains relatively stable as \(e\) increases.

\vspace{-2mm}
\section{Related Work}
\label{sec:related_work}

Reporting the intervals that overlap a query interval has been studied for decades. The classical interval tree~\cite{e80} answers such a query in $O(\log n+k)$ time using $O(n)$ space, and underlies many later structures. For main-memory workloads, HINT~\cite{cbm22} and LIT~\cite{gpn24} partition the domain to answer overlap queries with high throughput on modern hardware, while composite indexes such as the multi-version B-tree~\cite{bgo+96} and the timeline index~\cite{map+13} integrate overlap search into full database systems. All of these structures return the entire overlap answer, whose size $k$ can reach $\Theta(n)$.

Independent range sampling (IRS) returns random samples from a query
answer instead of reporting it in full. Hu et al.~\cite{hqt14}
introduced IRS for one-dimensional ranges on real-valued keys, using
\(O(n)\) space and \(O(\log n+t)\) query time. Subsequent work extended IRS to weighted sampling~\cite{aw17} and dynamic data~\cite{zjw23}, and studied multidimensional point data using range-trees~\cite{t22}, halfspace structures~\cite{ap19}, kd-trees~\cite{xpm+21}, and hashing-based methods~\cite{ahm+22}. For interval data, Amagata~\cite{a24} introduced the augmented interval tree, supporting
uniform and weighted IRS in \(O(\log^2 n+t)\) and
\(O(\log^2 n+t\log n)\) time, respectively, with \(O(n\log n)\) space.
FIRAS~\cite{a26firas} unifies overlap reporting, counting, and uniform
IRS in linear space, and extends the framework to evolving-domain
interval data. Existing IRS methods use sampling probabilities that are
either uniform or determined by query-independent per-interval weights;
they cannot distinguish intervals by how much they overlap the query.
Our framework supports such query-dependent probabilities while
recovering uniform and weighted interval IRS as the special cases
\(\alpha(I)=1,\beta(I)=0\) and \(\beta(I)=0\), respectively.
Our samplers also build on primitives from this literature:
range- and prefix-sampling structures over arrays~\cite{hqt14,t22,zjw23} and their tree-based dynamic counterparts~\cite{zjw23}.

Bouros and Mamoulis~\cite{bm25} introduced relevance reporting queries for interval data, scoring each interval by the overlap length \(|I\cap q|\) or one of three normalized variants. They developed score-bound pruning techniques for threshold and top-\(k\) retrieval. Although these queries use the same overlap-length signal as our overlap-aware weight, they retain only the intervals above a threshold or in the top-\(k\), whereas an IOAS query draws from the entire overlap answer. To our knowledge, sampling intervals with probabilities that depend on their overlap with the query has not been studied before, in either the static or the fully dynamic setting.

\vspace{-1mm}
\section{Conclusion}
\label{sec:conclusion}

We studied independent overlap-aware sampling (IOAS) over interval data, extending interval sampling from uniform or query-independent weights to probabilities that depend on the overlap with the query. We developed linear-space static and fully dynamic interval-tree indexes that sample from a decomposition of the overlap answer without enumerating its intervals. Experiments on real-world interval datasets show that our indexes often reduce query time by at least an order of magnitude relative to the baselines. This advantage persists under dynamic workloads, though achieving efficient worst-case update time remains an interesting open problem. These results establish overlap-aware probabilities as a practical sampling semantic for interval data.

\bibliographystyle{ACM-Reference-Format}
\bibliography{fv-references}

\appendix
\suppressfloats[t]
\section{Sampling on Balanced Trees}
\label{app:tree-sampling}

\begin{figure}[t]
    \centering
    \setlength{\parskip}{0pt}
    \captionsetup{skip=4pt}
    \includegraphics[width=63.57mm]
        {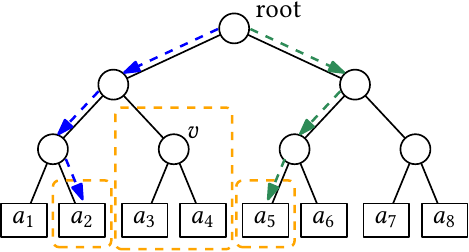}\par
    \caption{Canonical decomposition of a query interval
    \([x_1,x_2]\) that covers the keys of the items
    \(a_2,\ldots,a_5\). The dashed arrows are the search paths of
    \(x_1\) and \(x_2\); the highlighted boxes mark the three canonical
    subtrees, rooted at \(a_2\), \(v\), and \(a_5\).}
    \label{fig:bst_canonical}
    \Description{The two search paths end at leaves a2 and a5. The subtree rooted at v covers leaves a3 and a4, so the three highlighted subtrees cover exactly the four consecutive leaves from a2 to a5.}
\end{figure}

This appendix gives self-contained constructions of the sampling
structures our indexes build on. Appendix~\ref{app:tree:canonical}
builds the {\em dynamic tree sampler} used by the fully dynamic
structure of Section~\ref{sec:dynamic}. Appendix~\ref{app:array-sampling}
builds the two practical array samplers of
Section~\ref{sec:full:practical}, the practical range sampler and the
prefix sampler. These structures are built on standard balanced binary search trees, and the array samplers use the ideas in~\cite{t22,zjw23}.

\subsection{The Dynamic Tree Sampler}
\label{app:tree:canonical}

Recall the problem from Section~\ref{sec:dynamic}.
We maintain a set \(X\) of keyed, weighted items and let
\(m=|X|\) denote its current size. Each item carries a real key and a
nonnegative weight, and distinct items may share a key. The
structure must support item insertions and deletions as well as three
operations on a query interval \([x_1,x_2]\): the {\em range sum},
the {\em range sampling}, and the {\em range update}.

\noindent{\bf Augmented BST.}
We store the items at the leaves of a balanced binary tree \(T\) of
height \(O(\log m)\), from left to right in nondecreasing key order.
An internal tie-breaker orders items with equal keys.
The tree is {\em leaf-oriented}: the items reside only at the leaves,
while every internal node \(u\) stores a routing key for this
tie-broken order, its item count, and its {\em subtree weight}
\(\operatorname{W}(u)\), the total weight of the items in its subtree
\(T_u\). Because the leaf order follows the key order, the leaves of
\(T_u\) hold a run of consecutive items, whose keys fall in an interval
of the key space. The tree occupies \(O(m)\) space and, once the items
are sorted, is built bottom-up in \(O(m)\) time.

\extraspacing{\bf Canonical decomposition.}
Fix a query interval \([x_1,x_2]\). A node \(u\) of \(T\) is a
{\em canonical node} of \([x_1,x_2]\) if \(T_u\) is a maximal
subtree whose items all have keys in the query interval. The
{\em canonical decomposition} \(\mathcal C\) of
\([x_1,x_2]\) is the set of its canonical nodes. It can be verified that the
subtrees of the canonical nodes are pairwise disjoint, and together
their leaves hold exactly the items whose keys fall in \([x_1,x_2]\). Furthermore, the canonical decomposition can be found by searching
for the first item whose key is at least \(x_1\) and the last item whose
key is at most \(x_2\), and collecting the maximal subtrees between the
two search paths. The lower- and upper-bound searches include all items
whose keys equal either endpoint, despite the internal tie-breaker. The
decomposition takes \(O(\log m)\) time and contains
\(O(\log m)\) canonical nodes. In
Figure~\ref{fig:bst_canonical}, the query interval covers the keys of
\(a_2,\ldots,a_5\), and the canonical decomposition is
\(\mathcal C=\{a_2,v,a_5\}\): the singleton leaves \(a_2\) and
\(a_5\), and the node \(v\) whose subtree covers \(a_3\) and \(a_4\).

The canonical decomposition immediately yields the range sum: the
total weight of the items whose keys are in \([x_1,x_2]\) is
\(\operatorname{W}([x_1,x_2])=\sum_{u\in\mathcal C}\operatorname{W}(u)\),
computed in \(O(\log m)\) time from the stored subtree weights.

\extraspacing{\bf Tree node sampling.}
The next tool solves the {\em tree node sampling} problem (called tree
sampling in~\cite{t22}). Given a node \(u\) of \(T\) with
\(\operatorname{W}(u)>0\), a query returns a random item stored in the
subtree \(T_u\), where each item is returned with probability
proportional to its weight; the outputs of different queries must be
mutually independent.

The problem is solved by a {\em weighted descent}. Starting from
\(u\), we repeatedly move to a child: at each internal node, we choose
the left or the right child with probability proportional to its
subtree weight, and we stop upon reaching a leaf, whose item is
returned. Each step takes \(O(1)\) time using the stored subtree
weights, so the descent finishes in \(O(\log m)\) time. Its
correctness follows from a telescoping product: for a leaf of \(T_u\)
holding an item of weight \(w\), the probability of reaching that leaf
is the product of the child-selection probabilities along the path
from \(u\), and every intermediate subtree weight cancels, leaving
\(w/\operatorname{W}(u)\). Fresh random choices make the outputs of
different queries mutually independent.

\extraspacing{\bf Range sampling.}
The two tools combine into the range-sampling operation. Given
\([x_1,x_2]\), we compute its canonical decomposition \(\mathcal C\)
and the range sum \(\operatorname{W}([x_1,x_2])\). Assuming that
this total is positive, we select a canonical node \(u\in\mathcal C\)
with probability
\(\operatorname{W}(u)/\operatorname{W}([x_1,x_2])\) and then perform a
weighted descent from \(u\). An item of weight \(w\) whose key falls
in \([x_1,x_2]\) is returned with probability
\[
\frac{\operatorname{W}(u)}{\operatorname{W}([x_1,x_2])}
\cdot
\frac{w}{\operatorname{W}(u)}
=
\frac{w}{\operatorname{W}([x_1,x_2])},
\]
where \(u\) is the unique canonical node whose subtree contains the
item. The decomposition, the selection of \(u\) by a scan of
\(\mathcal C\), and one descent each take \(O(\log m)\) time, so one
weighted sample is drawn in \(O(\log m)\) time. Continuing the example
in Figure~\ref{fig:bst_canonical}, the sampler first chooses among the
three canonical subtrees \(a_2\), \(v\), and \(a_5\) in proportion to
\(\operatorname{W}(a_2)\), \(\operatorname{W}(v)\), and
\(\operatorname{W}(a_5)\); if it chooses \(v\), a weighted descent
returns \(a_3\) or \(a_4\) in proportion to their weights.

\extraspacing{\bf Updates.}
\label{app:bst-sampling}
Insertions and deletions use textbook machinery. We realize \(T\) as
an AVL tree (or any balanced BST): an update inserts or removes one
leaf at its key position and refreshes the routing keys, item counts,
and subtree weights on the leaf-to-root path, and a rotation recomputes
the aggregates of the affected nodes from their children in \(O(1)\)
time. Each insertion or deletion therefore takes \(O(\log m)\) time,
and the queries above are unaffected.

The range update is performed by standard range reporting. Given the query range $[x_1, x_2]$, we enumerate all the items whose keys fall in the range by traversing the subtrees of the canonical nodes of $[x_1, x_2]$. Then, we update the weights of these items accordingly. If \(s\) items have keys in \([x_1,x_2]\), the traversal visits the \(s\) leaves and the internal nodes of their canonical subtrees. It then refreshes the
\(O(\log m)\) nodes on the two boundary search paths, so the range update takes \(O(s+\log m)\) time.

In summary, the dynamic tree sampler occupies \(O(m)\) space, supports
insertions, deletions, range sums, and range samples in \(O(\log m)\)
time each, and performs a range update over \(s\) items in
\(O(s+\log m)\) time. This establishes the guarantees claimed in
Section~\ref{sec:dynamic}. On a static array, the query costs can be
reduced further; this is the subject of
Appendix~\ref{app:array-sampling}.

\subsection{Proofs of the Practical Array Samplers}
\label{app:array-sampling}

This subsection constructs the two practical array samplers of
Section~\ref{sec:full:practical}: the practical range
sampler~\cite{t22,zjw23}, which occupies \(O(m)\) space and answers a
range sampling query with \(t\) samples in \(O(\log m+t)\) time, and
the prefix sampler, which occupies \(O(m)\) space and answers a prefix
sampling query in \(O(t\cdot\log\log m)\) time. Throughout,
\(\mathcal A[1],\ldots,\mathcal A[m]\) is a static array in which item
\(\mathcal A[i]\) carries a nonnegative weight \(w_i\), and a query
returns \(t\) independent samples from a subarray, drawing each item
with probability proportional to its weight. All samples are drawn
with replacement using fresh random choices. The machinery of
Appendix~\ref{app:tree:canonical} applies to arrays directly by taking
the key of \(\mathcal A[i]\) to be its index \(i\), so that a subarray
\(\mathcal A[\ell{:}r]\) is the key range \([\ell,r]\).

Beyond Appendix~\ref{app:tree:canonical} and the alias structure of
Section~\ref{sec:pre:primitives}, the two constructions rely on one key
idea: {\em grouping}~\cite{t22,zjw23}. We partition
\(\mathcal A\) into blocks of \(\Theta(\log m)\) consecutive items and
prepare alias structures over the blocks in advance. A query range then
consists of a run of complete blocks, which the precomputed structures
serve in \(O(1)\) time per sample, plus at most two partial boundary
blocks, each so short that it can be processed from scratch in
\(O(\log m)\) time. The two constructions differ in how they treat the
boundary: the range sampler processes its two boundary blocks at query
time, which costs an \(O(\log m)\)-time setup per query, whereas the
prefix sampler prepares the run of complete blocks of {\em every}
prefix in advance,
eliminating the setup at the price of an \(O(\log\log m)\)-time draw
inside its single partial block. Zero-weight collections receive no alias
structure; if the entire queried range has zero weight, the primitive
returns no sample.

\subsubsection{The Practical Range Sampler}

The practical range sampler answers a query with an
\(O(\log m)\)-time setup, after which each sample is drawn in \(O(1)\)
time.

\extraspacing{\bf Data structure.}
Set the block size \(B=\left\lceil c\log_2(m+1)\right\rceil\) for a
constant \(c>0\), and partition \(\mathcal A\) into
\(b=\left\lceil{m}/{B}\right\rceil\) consecutive blocks
\(G_1,\ldots,G_b\); for a block \(G\), let
\(\operatorname{W}(G)=\sum_{\mathcal A[i]\in G} w_i\) be its total weight.
The structure has two levels.
\myitems{
    \item {\em Block-local structures.} For each block \(G\), we
    store prefix sums of the item weights inside \(G\), which give the
    total weight of any subrange of \(G\) in \(O(1)\) time, and we build
    an alias structure over the items of \(G\), which draws an item
    \(\mathcal A[i]\in G\) with probability \(w_i/\operatorname{W}(G)\) in
    \(O(1)\) time.

    \item {\em The block tree.} We build the leaf-oriented
    balanced tree of Appendix~\ref{app:tree:canonical} over the block
    sequence \(G_1,\ldots,G_b\), treating each block \(G\) as an item of
    weight \(\operatorname{W}(G)\) keyed by its index. Every tree node
    \(u\) stores its subtree weight \(\operatorname{W}(u)\) and, in
    addition, an alias structure over the blocks in its subtree. The
    latter allows a block to be drawn directly from any canonical
    subtree, without performing a weighted descent.
}
The block-local structures use \(O(m)\) space and construction time
in total. Each block appears in the alias structures of its \(O(\log b)\)
ancestors, so the node alias structures also total \(O(b\log b)=O(m)\) in
size and construction time, since \(B=\Theta(\log m)\).

\extraspacing{\bf Query algorithm.}
Given an index range \([\ell,r]\), let \(Q=\mathcal A[\ell{:}r]\) be the
queried subarray. Call a block \(G\) {\em complete} if
\(G\subseteq Q\), and a {\em boundary block} if it contains both an item
in \(Q\) and an item outside \(Q\). Then \(Q\) consists of the queried
portions of at most two
boundary blocks and one run of complete blocks. For a boundary block
\(G\), the queried items are \(G\cap Q\), with total weight
\(\operatorname{W}(G\cap Q)=\sum_{\mathcal A[i]\in G\cap Q}w_i\) obtained
from the prefix sums of \(G\) in \(O(1)\) time. Since \(G\cap Q\) contains
at most \(B\) items, we build a temporary alias structure over these items
in \(O(B)\) time whenever \(\operatorname{W}(G\cap Q)>0\). The top-down search of Appendix~\ref{app:tree:canonical}
decomposes the run of complete blocks into \(O(\log b)\) canonical nodes
of the block tree.

The queried portions of the boundary blocks and the canonical nodes form
disjoint query units. A boundary unit \(G\cap Q\) has weight
\(\operatorname{W}(G\cap Q)\), and a canonical node \(u\) has weight
\(\operatorname{W}(u)\). We build a top-level alias structure over the
positive-weight units. It contains \(O(\log b)\) units and takes
\(O(\log b)\) time to construct. Together with the temporary boundary
alias structures and the canonical decomposition, the query setup takes
\(O(B+\log b)=O(\log m)\) time.

To draw a sample, the top-level alias structure first selects a query unit
proportionally to its weight. If it selects a boundary unit, the
corresponding temporary alias structure returns an item. If it selects a
canonical node \(u\), the alias structure stored at \(u\) selects a block
\(G\), and the alias structure of \(G\) then selects an item. Thus, after
the setup, each sample takes \(O(1)\) time.

\extraspacing{\bf Correctness.}
Let \(\operatorname{W}_{\text{total}}=\sum_{j=\ell}^{r}w_j\) be the total
weight of \(Q\), and assume that \(\operatorname{W}_{\text{total}}>0\).
The boundary units and the canonical subtrees covering the complete blocks
form a disjoint partition of \(Q\). Their weights therefore sum to
\(\operatorname{W}_{\text{total}}\), and omitting zero-weight units does
not affect this sum.

Consider an item \(\mathcal A[i]\in G\cap Q\) from a boundary block
\(G\). The top-level alias structure selects \(G\cap Q\) with probability
\(\operatorname{W}(G\cap Q)/\operatorname{W}_{\text{total}}\), and the
temporary alias structure of \(G\cap Q\) selects \(\mathcal A[i]\) with
probability \(w_i/\operatorname{W}(G\cap Q)\). Hence,
\(\mathcal A[i]\) is returned with probability
\[
 \frac{\operatorname{W}(G\cap Q)}{\operatorname{W}_{\text{total}}}
 \cdot \frac{w_i}{\operatorname{W}(G\cap Q)}
 =\frac{w_i}{\operatorname{W}_{\text{total}}}.\]

Now consider an item \(\mathcal A[i]\) in a complete block \(G\). Because
the canonical subtrees are disjoint, \(G\) belongs to a unique canonical
subtree rooted at some node \(u\). The top-level alias structure selects
\(u\) with probability
\(\operatorname{W}(u)/\operatorname{W}_{\text{total}}\), the alias
structure stored at \(u\) selects \(G\) with probability
\(\operatorname{W}(G)/\operatorname{W}(u)\), and the alias structure of
\(G\) selects \(\mathcal A[i]\) with probability
\(w_i/\operatorname{W}(G)\). Consequently, \(\mathcal A[i]\) is
returned with probability
\[
 \frac{\operatorname{W}(u)}{\operatorname{W}_{\text{total}}}
 \cdot\frac{\operatorname{W}(G)}{\operatorname{W}(u)}
 \cdot \frac{w_i}{\operatorname{W}(G)}
 =\frac{w_i}{\operatorname{W}_{\text{total}}}.\]

Thus every item in \(Q\) is returned with the required probability, and
fresh random choices make the returned samples mutually independent.
The space and construction bounds are as established above; with an
\(O(\log m)\)-time query setup and \(O(1)\) time per sample, \(t\)
independent samples are returned in \(O(\log m+t)\) time. This
establishes the practical range sampler.

\subsubsection{The Prefix Sampler}

The prefix sampler avoids the \(O(\log m)\)-time query setup of the range
sampler by preparing the run of complete blocks of every prefix in advance.
It reuses the blocks \(G_1,\ldots,G_b\), their block-local structures, and
the balanced block tree constructed above. We describe only the
differences from the range sampler.

\extraspacing{\bf Data structure.}
Two additions are made.
\myitems{
    \item {\em Block-weight prefix sums.} We store prefix sums over the
    block weights \(\operatorname{W}(G_1),\ldots,\operatorname{W}(G_b)\);
    for any \(p\in[1,b]\), they give the total weight of the block prefix
    \(G_1,\ldots,G_p\) in \(O(1)\) time.

    \item {\em Prepared prefix decompositions.} For each \(p\in[1,b]\), we
    precompute the canonical decomposition of the block prefix
    \(G_1,\ldots,G_p\) in the balanced block tree and store its
    \(O(\log b)\) canonical nodes, whose subtrees partition the prefix.
    Over the positive-weight nodes, we build a prefix-specific alias
    structure, assigning each node \(u\) the weight \(\operatorname{W}(u)\).
    When this block prefix is queried, a canonical node can thus be
    selected directly, without reconstructing the decomposition.
}
Computing and storing the decomposition and the alias structure for one
prefix takes \(O(\log b)\) time and space, so all \(b\) prefixes require
\(O(b\log b)=O(m)\) total space and construction time.

\extraspacing{\bf Query algorithm.}
For a queried prefix \(Q=\mathcal A[1{:}r]\), let
\(p=\lfloor r/B\rfloor\) be the number of size-\(B\) blocks it contains; the
remaining items, if any, form a queried prefix of \(G_{p+1}\), which we
call the {\em terminal block}. We regard the complete-block prefix
\(G_1,\ldots,G_p\) and the queried portion of \(G_{p+1}\) as two
query units, whose total weights are obtained in \(O(1)\) time from the
block-weight prefix sums and the within-block prefix sums, respectively. To draw a sample, we choose between the positive-weight units
proportionally to their total weights and proceed within the chosen
unit.
\myitems{
    \item {\em The complete-block prefix.} Its prepared alias structure
    selects a canonical node \(u\), the alias structure stored at \(u\)
    selects a block \(G\), and the alias structure of \(G\) selects an
    item. Each draw takes \(O(1)\) time.

    \item {\em The terminal block.} We sample from its queried portion by
    {\em inversion}: we draw a uniform random value \(x\) from
    \([0,W_G)\), where \(W_G\) is the portion's total weight, binary-search the within-block prefix
    sums for the first prefix sum exceeding \(x\), and return the
    corresponding item, which is thus drawn with probability proportional
    to its weight. Since the terminal block holds at most \(B\) items,
    the binary search takes \(O(\log B)=O(\log\log m)\) time.
}

\extraspacing{\bf Correctness.}
Let \(W_Q\) be the total weight of the queried prefix \(Q\), and
assume that \(W_Q>0\). The two query units are disjoint and together cover
\(Q\), so their total weights sum to \(W_Q\). Consider first an item
\(\mathcal A[i]\) in the queried portion of the terminal block, whose
total weight is \(W_G\). This unit is chosen with probability
\(W_G/W_Q\), and the inversion then returns \(\mathcal A[i]\) with
probability \(w_i/W_G\), for an overall probability of \(w_i/W_Q\). Now
consider an item \(\mathcal A[i]\) in a complete block \(G\), and let
\(W_P\) denote the total weight of the complete-block prefix. This unit
is chosen with probability \(W_P/W_Q\). The three alias structures then
select the canonical node \(u\) whose subtree contains \(G\), the block
\(G\), and the item \(\mathcal A[i]\), with probabilities
\(\operatorname{W}(u)/W_P\), \(\operatorname{W}(G)/\operatorname{W}(u)\),
and \(w_i/\operatorname{W}(G)\); as in the range sampler, the product
telescopes, and \(\mathcal A[i]\) is again returned with probability
\(w_i/W_Q\). Fresh random choices make the samples mutually
independent. The space and
construction bounds are as established above; each query identifies its
two units in \(O(1)\) time and spends \(O(1)\) time per sample,
except an \(O(\log B)=O(\log\log m)\)-time binary search when a sample
lands in the terminal block. Therefore, \(t\) independent samples are
returned in \(O(t\cdot\log\log m)\) time. This establishes the prefix
sampler.

\section{Proof of Lemma~\ref{lmm:boundary_path_canonical_node}}
\label{app:interval_tree_candidate_discovery}
\label{app:decomposition_correctness}

This appendix proves Lemma~\ref{lmm:boundary_path_canonical_node},
using the notation of
Section~\ref{sec:pre:interval-tree}.
Fix a query \(q\). Every piece \(P\in\mathcal P(q)\) is a subset of
\(\Ov(q)\): a boundary piece contains only intervals of some
\(\sigma_v\) that overlap \(q\), and every interval in a canonical piece
is contained in \(q\) by the query-containment property of
Section~\ref{sec:query-decomposition}. It remains to prove that the
pieces cover \(\Ov(q)\) and are pairwise disjoint.

\extraspacing{\bf Coverage property.}
Fix an interval \(I\in\Ov(q)\), and let \(u\) be the unique node with
\(I\in\sigma_u\). If \(u\) is a boundary-path node, then \(I\) belongs
to its boundary piece by definition.

Suppose instead that \(u\) is not a boundary-path node. On the path from
the root to \(u\), let \(w\) be the first node that lies on neither
search path, and let \(y\) be its parent. By the choice of \(w\), \(y\)
is a boundary-path node, \(w\) lies on neither search path, and
\(u\in\subtree(w)\), so \(I\in\S_w\). Thus, \(w\) satisfies the two path
conditions in the definition of a canonical node. It remains only to
prove that \(\I_w\subseteq q\).

There are two possible positions for \(w\) relative to the search paths:
\myitems{
    \item Suppose that \(w\) hangs outside the two paths, say to the left
    of \(\pi_\ell\). The search for \(q_\ell\) bypasses \(w\) at \(y\),
    so \(w\) is the left child of \(y\) and \(c_y\le q_\ell\). By the
    recursive interval-tree construction, every interval \(J\in\S_w\) satisfies
    \(J.r<c_y\le q_\ell\), so no such interval overlaps \(q\). This
    contradicts \(I\in\S_w\cap\Ov(q)\). The case in which \(w\) hangs to
    the right of \(\pi_r\) is symmetric.

    \item The exterior position is impossible, so \(w\) hangs between
    \(\pi_\ell\) and \(\pi_r\). Let \(z\) be the last node shared by the
    two paths. By symmetry, suppose that \(w\) hangs from \(\pi_\ell\).
    Then \(y\) lies below \(z\), and \(w\) is the right child of \(y\).
    The search for \(q_\ell\) turns left or terminates at \(y\),
    so \(c_y\ge q_\ell\). Since \(w\) is the right child of \(y\), every
    interval in \(\S_w\) lies entirely to the right of \(c_y\); hence the
    left endpoint of \(\I_w\) is at least \(q_\ell\). Moreover, \(w\)
    lies in the left subtree of \(z\), so every interval in \(\S_w\) lies
    entirely to the left of \(c_z\); hence the right endpoint of \(\I_w\)
    is at most \(c_z\). The search for \(q_r\) turns right or terminates
    at \(z\), so \(c_z\le q_r\). Therefore,
    \(\I_w\subseteq[q_\ell,q_r]=q\). The
    case in which \(w\) hangs from \(\pi_r\) is symmetric.
}
Therefore, \(w\) is canonical and \(I\in\S_w\), proving coverage.

\extraspacing{\bf Disjointness.}
The coverage proof shows that every interval in \(\Ov(q)\)
belongs to at least one piece. We now prove uniqueness. Recall that a
boundary piece uses intervals stored at one boundary-path node, whereas
a canonical piece uses the intervals stored in the subtree of its
canonical node. Since every interval is stored at exactly one node, it
suffices to show that the node sets underlying distinct pieces are
disjoint. We use two structural facts:
\myitems{
    \item Every ancestor of a boundary-path node lies on the same search
    path. Hence, the subtree of a node that lies on neither search path
    contains no boundary-path node.

    \item No canonical node is an ancestor of another. Otherwise, if
    \(w\) were an ancestor of \(w'\), the boundary-path parent of \(w'\)
    would lie in \(\subtree(w)\), contradicting the first fact.
}
These facts cover all three possible pairs of pieces:
\myitems{
    \item Distinct boundary pieces come from distinct boundary-path
    nodes, so their stored interval sets are disjoint.

    \item A canonical subtree contains no boundary-path node, so it
    shares no node with a boundary piece.

    \item The roots of two canonical pieces have no ancestor--descendant
    relationship, so their subtrees are disjoint.
}
Thus, the pieces are pairwise disjoint. Together with coverage and
the fact that every piece is a subset of \(\Ov(q)\), they form a
disjoint partition of \(\Ov(q)\).

Finally, we bound the number of pieces. The two search paths
\(\pi_\ell\) and \(\pi_r\) contain \(O(\log n)\) nodes, since the tree
height is \(O(\log n)\); hence there are \(O(\log n)\) boundary pieces.
Every canonical node is a child of a boundary-path node, and each node
has at most two children, so there are also \(O(\log n)\) canonical
pieces. Therefore, \(|\mathcal P(q)|=O(\log n)\). This finishes the
proof of Lemma~\ref{lmm:boundary_path_canonical_node}.

\section{Correctness Proof of Theorem~\ref{thm:overlap_component}}
\label{app:linear_overlap_details}

This appendix proves the correctness claim of
Theorem~\ref{thm:overlap_component}: each of the \(t\) returned samples
is an interval \(I\in\Ov(q)\) drawn with probability
\(\beta(I)\cdot|I\cap q|/\operatorname{W}_{\beta}(q)\), and the samples
are mutually independent. Assume
\(\operatorname{W}_{\beta}(q)>0\); pieces of zero total weight are
omitted from the top-level alias structure.

\extraspacing{\bf Reduction to one piece.}
By Lemma~\ref{lmm:boundary_path_canonical_node}, the pieces in
\(\mathcal P(q)\) form a disjoint partition of \(\Ov(q)\). Fix an
interval \(I\in\Ov(q)\), and let \(P\) be its unique piece. If
\(\operatorname{W}_{\beta}(P,q)=0\), then
\(\beta(I)\cdot|I\cap q|=0\), and \(I\) is never returned. Hence, assume
\(\operatorname{W}_{\beta}(P,q)>0\). The piece setup computes every
piece's total weight exactly, so the top-level alias structure selects
\(P\) with probability
\(\operatorname{W}_{\beta}(P,q)/\operatorname{W}_{\beta}(q)\).
It therefore suffices to show that, conditioned on selecting \(P\), its
piece sampler returns \(I\) with probability
\(\beta(I)\cdot|I\cap q|/\operatorname{W}_{\beta}(P,q)\).
Multiplying the two probabilities then gives
\(\beta(I)\cdot|I\cap q|/\operatorname{W}_{\beta}(q)\), as required.

\extraspacing{\bf Canonical piece.}
Let \(P\) be canonical. By the query-containment property of
Section~\ref{sec:query-decomposition}, every interval in \(P\) is
contained in \(q\). Hence, \(|I\cap q|=|I|\), and the range sampler on
\(P\)'s range of \(A_\T\), under item weight
\(\beta(I)\cdot|I|\), returns \(I\) with probability
\(\beta(I)\cdot|I|/\operatorname{W}_{\beta}(P,q)\), which equals
\(\beta(I)\cdot|I\cap q|/\operatorname{W}_{\beta}(P,q)\).

\extraspacing{\bf One-sided boundary piece.}
Let \(P\) be a left one-sided boundary piece at node \(v\), so
\(q_r\le c_v\) and \(P\) is a prefix of \(L_v^\ell\). The right
one-sided case is symmetric. Recall from
Section~\ref{sec:overlap:overview} the slabs
\(\Gamma_1,\ldots,\Gamma_{m_v}\). The intervals crossing \(\Gamma_i\) form
the prefix \(L_v^\ell[1{:}i]\), which we call its {\em crossing prefix}; its total
\(\beta\)-value is \(\beta_i\), and the contribution is
\(\operatorname{con}(\Gamma_i)=|q\cap\Gamma_i|\cdot\beta_i\), which by
Equation~\eqref{eqn:slab_decomposition-1} satisfies
\[
    \operatorname{W}_{\beta}(P,q)
    =
    \sum_i \operatorname{con}(\Gamma_i).
\]

The slab level selects \(\Gamma_i\) with probability
\(\operatorname{con}(\Gamma_i)/\operatorname{W}_{\beta}(P,q)\).
Indeed, each of the one or two end slabs is assigned its exact clipped
contribution, while every fully covered middle slab has stored weight
\(|\Gamma_i|\cdot\beta_i=\operatorname{con}(\Gamma_i)\) and is selected
by the range sampler on the slab array in proportion to this value.
Slabs disjoint from \(q\) have zero contribution and are never
selected. Once \(\Gamma_i\) is selected, a range-sampling query over the
crossing prefix \(L_v^\ell[1{:}i]\) of \(L_v^\ell\), whose
total \(\beta\)-value is \(\beta_i\), returns each
\(I\in L_v^\ell[1{:}i]\) with probability \(\beta(I)/\beta_i\).

Now fix \(I=L_v^\ell[h]\) in \(P\). If \(\beta(I)=0\), the sampler never
returns \(I\), and the desired probability is zero. Suppose
\(\beta(I)>0\). The interval belongs to the crossing prefix of
\(\Gamma_i\) exactly when \(i\ge h\). Conditioned on selecting \(P\),
its return probability is therefore
\[
    \sum_{i\ge h}
    \frac{|q\cap\Gamma_i|\cdot\beta_i}
         {\operatorname{W}_{\beta}(P,q)}
    \cdot
    \frac{\beta(I)}{\beta_i}
    =
    \frac{\beta(I)}{\operatorname{W}_{\beta}(P,q)}
    \sum_{i\ge h}|q\cap\Gamma_i|.
\]
Among the left-side slabs, \(I\) crosses exactly those with
\(i\ge h\), and
their intersections with \(q\) partition \(I\cap q\). Thus,
\(\sum_{i\ge h}|q\cap\Gamma_i|=|I\cap q|\), which gives the required
conditional probability.

\extraspacing{\bf Straddling piece.}
Suppose \(P\) is straddling at node \(v\), so
\(q_\ell<c_v<q_r\). Split \(q\) at the key into
\(q^-=[q_\ell,c_v]\) and \(q^+=[c_v,q_r]\). The sampler first chooses a
side in proportion to
\(\operatorname{W}_{\beta}(P,q^-)\) and
\(\operatorname{W}_{\beta}(P,q^+)\), omitting a side whose total weight
is zero, and then invokes the corresponding one-sided sampler. When both
totals are positive, the one-sided result above gives
\[
\begin{aligned}
&\frac{\operatorname{W}_{\beta}(P,q^-)}
       {\operatorname{W}_{\beta}(P,q)}
 \cdot
 \frac{\beta(I)\cdot|I\cap q^-|}
      {\operatorname{W}_{\beta}(P,q^-)}
\\[-1mm]
&\quad+
 \frac{\operatorname{W}_{\beta}(P,q^+)}
      {\operatorname{W}_{\beta}(P,q)}
 \cdot
 \frac{\beta(I)\cdot|I\cap q^+|}
      {\operatorname{W}_{\beta}(P,q^+)}
=
 \frac{\beta(I)\cdot|I\cap q|}
      {\operatorname{W}_{\beta}(P,q)}.
\end{aligned}
\]
The equality follows because
\(\operatorname{W}_{\beta}(P,q)=
\operatorname{W}_{\beta}(P,q^-)+
\operatorname{W}_{\beta}(P,q^+)\) and
\(|I\cap q|=|I\cap q^-|+|I\cap q^+|\); the shared point \(c_v\) has
zero length.
If one side has zero total weight, the same calculation holds after
omitting its zero term.

\extraspacing{\bf Independence.}
The top-level alias structure draws the \(t\) piece choices
independently, forming a sequence of length \(t\). For
batching, the algorithm records the multiplicities but preserves the
occurrence positions in each sequence; it groups draws assigned to the
same piece, slab, or crossing prefix. Within each selected piece, the
side and slab choices likewise form sequences before they are batched.
Conditioned on all these choice sequences, all range-sampling
calls use fresh randomness, so the within-group draws are
independent. At each level, the draws returned for a group replace
that group's occurrences, one each. Consequently, batching changes only
the evaluation order and yields the same joint distribution as executing
all \(t\) samples independently. Hence, the returned samples are
mutually independent and have the required distribution. This completes
the correctness proof of Theorem~\ref{thm:overlap_component}.

\section{Details of the Dynamic IOAS Sampler}
\label{app:dynamic-updates}

This appendix gives the complete dynamic IOAS construction of
Section~\ref{sec:dynamic}. We describe its maintained structure and its update
and query algorithms, and prove the \(O(n)\) space bound, the
\(O(\log^2 n+t\cdot\log n)\) query time, and correctness.

\extraspacing{\bf Maintained structure.}
Every auxiliary sampler below is an instance of the dynamic tree sampler
of Appendix~\ref{app:tree:canonical}, which maintains keyed, weighted items
under insertion, deletion, range-sum queries, range-sampling queries, and
range updates.

The structure has three layers: the interval-tree backbone maintains the
tree topology and the metadata behind the piece decomposition, in-node structures serve boundary
pieces, and two structures shared by the entire tree serve canonical pieces.

The backbone follows the interval-tree routing rules of
Section~\ref{sec:pre:interval-tree}. For every node \(v\), it maintains the
subtree interval count \(\operatorname{size}(v)=|\S_v|\) and the extrema
\(\ell_{\min}(\S_v)\) and \(r_{\max}(\S_v)\), which determine the domain
interval \(\I_v\). Fix a constant \(\rho\in(1/2,1)\). We call \(v\)
imbalanced if the subtree of either child contains more than
\(\rho\operatorname{size}(v)\) intervals. After an update, an imbalanced
subtree is rebuilt as described below.

The in-node structures provide access to boundary pieces. Consider
the left side of a node \(v\); the right side is symmetric. We maintain three
dynamic tree samplers:
\myitems{
    \item To compute the total \(\alpha\)-weight of a left
    boundary piece and sample an interval from it, the \(\alpha\)-endpoint sampler contains every
    \(I\in\sigma_v\), with search key \(I.\ell\) and weight \(\alpha(I)\).

    \item To draw an interval after a slab \(\Gamma_i\) is selected,
    the \(\beta\)-endpoint sampler contains the same intervals and search keys, but
    weights \(I\) by \(\beta(I)\). The intervals crossing \(\Gamma_i\) are
    exactly those with left endpoint at most \(s_i\), so they form the search-key
    range \(({-}\infty,s_i]\) in this sampler.

    \item To compute the \(\beta\)-only contribution and choose a slab,
    let \(s_1<\cdots<s_k\) be the distinct left endpoints in \(\sigma_v\)
    and set \(s_{k+1}=c_v\). The slab sampler has one item at every \(s_i\),
    representing \(\Gamma_i=[s_i,s_{i+1})\), where the last slab
    \(\Gamma_k=[s_k,c_v]\) is closed, as in
    Section~\ref{sec:overlap:overview}. The item has two distinct
    fields: its stored slab weight is
    \(\beta_i=\sum_{I\in\sigma_v:I.\ell\le s_i}\beta(I)\), whereas its
    sampling weight is \(|\Gamma_i|\cdot\beta_i\), the contribution of
    \(\Gamma_i\) when fully covered. The neighboring split points, together
    with \(c_v\) at the right boundary, determine every slab length. Thus,
    the sampler obtains the
    contribution of a fully covered run and chooses a slab from that run,
    while the stored \(\beta_i\) gives the clipped contribution
    \(|q\cap\Gamma_i|\cdot\beta_i\) of an end slab.
}

Canonical pieces use two global samplers shared by the entire interval
tree; these samplers are not replicated at individual nodes. Each contains
all \(n\) intervals, and the search key of an interval is the key \(c_v\) of the
node \(v\) that stores it. The first weights \(I\) by \(\alpha(I)\), and the second weights
it by \(\beta(I)\cdot|I|\). Different intervals may share a search key, as allowed
by the dynamic tree sampler. The following property identifies the search-key range
of a canonical piece.

\begin{lemma}
\label{lmm:global-key-range}
For every node \(v\), the subtree set \(\S_v\) consists exactly of the
intervals whose search keys in the global samplers belong to \(\I_v\).
\end{lemma}
\begin{proof}
Let \(I\) be stored at node \(w\), so its search key in either global sampler
is \(c_w\). If \(I\in\S_v\), then \(w\in\subtree(v)\). Since
\(I\in\sigma_w\), the interval contains \(c_w\); and the domain-interval
property of Section~\ref{sec:pre:interval-tree} gives
\(I\subseteq\I_v\). Hence, \(c_w\in\I_v\).

For the converse, recall that every node key in the left subtree of
\(u\) is smaller than \(c_u\), whereas every key in its right subtree is
larger; insertions and rebuilding preserve this strict order. Suppose that
\(w\notin\subtree(v)\). If \(w\) is an
ancestor of \(v\), then \(v\) lies in one child subtree of \(w\). If it is
the left child subtree, every interval in \(\S_v\) ends before \(c_w\), so
\(c_w>r_{\max}(\S_v)\); the right case is symmetric. Otherwise, let \(u\)
be the node where the root-to-\(v\) and root-to-\(w\) paths diverge. If \(v\)
lies in the left subtree of \(u\) and \(w\) in the right, every interval in
\(\S_v\) ends before \(c_u\), while \(c_w>c_u\). Thus,
\(c_w>r_{\max}(\S_v)\). The opposite case is symmetric. In every case,
\(c_w\notin\I_v\), proving the claim.
\end{proof}

Consequently, a range-sum or range-sampling query over \(\I_v\) on
either global sampler operates exactly on \(\S_v\). The whole structure uses
\(O(n)\) space: every interval contributes a constant number of endpoint and
global items, the number of distinct slab items at a node is at most
\(2|\sigma_v|\), and \(\sum_v|\sigma_v|=n\) because every interval is stored
at exactly one node. Since empty subtrees are removed after every update, each leaf of the
interval tree stores at least one interval, and the tree has at most \(n\)
leaves. A node that stores no interval must have two children, because it
would be imbalanced with only one. The number of such nodes is therefore
smaller than the number of leaves. Hence, the tree has \(O(n)\) nodes, and
these nodes and their metadata also occupy linear space.

\extraspacing{\bf Update algorithm.}
To insert an interval \(I\), we descend from the root. At a node \(u\),
we store \(I\) there if it contains \(c_u\); otherwise, we continue to the
left child when \(I.r<c_u\) and to the right child when \(I.\ell>c_u\). If
the required child does not exist, we create a leaf whose key is an endpoint
of \(I\). A deletion follows the same routing rules to locate the node \(v\)
storing \(I\).

The direct sampler updates occur at \(v\). On each side, we insert or
delete \(I\) in both endpoint samplers, using its endpoint as the search key and
\(\alpha(I)\) or \(\beta(I)\) as the weight. We also insert or delete \(I\)
in the two global samplers, under search key \(c_v\) and weights \(\alpha(I)\) and
\(\beta(I)\cdot|I|\).

The slab update requires more care. Consider the left side and write
\(x=I.\ell\). For an insertion, if no slab starts at \(x\), we insert that
split point. The new slab initially inherits the slab weight of its
predecessor, or zero if it becomes the first slab; inserting the split point
also shortens the predecessor slab when one exists. We then visit every slab
whose split point is at least \(x\), add \(\beta(I)\) to its stored slab
weight, and reset its sampling weight to
\(|\Gamma_i|\cdot\beta_i\). This traversal initializes the new slab's
sampling weight as well. We also refresh the shortened predecessor's
contribution because its length has changed. If a slab already starts at
\(x\), no split is needed, and the same traversal simply increases the
affected slab weights. Concretely, we use the leaf traversal underlying the
dynamic tree sampler's range update. At every visited leaf, we update the
stored \(\beta_i\), reset the sampling weight to
\(|\Gamma_i|\cdot\beta_i\), and then recompute the affected subtree totals
bottom-up. If the traversal visits \(s\) slab items, it takes
\(O(s+\log n)\) time, matching the bound in Section~\ref{sec:dynamic}.

A deletion reverses these operations: it subtracts \(\beta(I)\) from
the slab weight of every slab starting at or after \(x\) and refreshes their
sampling weights. If no remaining interval has left endpoint \(x\), it then
removes that split point. When a predecessor exists, its slab extends across
the removed split point and its contribution is refreshed; otherwise, the
next split point becomes the first. Thus, equal endpoints create only one slab
item, which is removed only after the last interval with that endpoint is
deleted. The right-side update is symmetric.

After the local changes, we remove any subtree that has become empty and
refresh the subtree counts and domain extrema along the affected path.

If the path contains an imbalanced node, we rebuild the highest
(closest-to-root) such node \(w\). Before rebuilding, we enumerate \(\S_w\)
and delete its items from the two global samplers. We then reconstruct a
static interval tree on \(\S_w\), rebuild all of its in-node samplers from
sorted orders, recompute its subtree metadata, and reinsert every interval
into the global samplers with the key of its new storing node as its search key. Standard
weight balancing ensures that this rule restores the balance invariant and
keeps the interval-tree height \(O(\log n)\) after every update.

\extraspacing{\bf Query algorithm.}
Given \(q=[q_\ell,q_r]\) and a sample size \(t\), the query retains the
setup and sampling phases of Algorithm~\ref{alg:query_template}. The setup
first follows the search paths of \(q_\ell\) and \(q_r\), which give the
boundary-path nodes, and identifies the canonical nodes by testing the
stored domain intervals of their off-path children against \(q\); this
yields the \(O(\log n)\) pieces in \(\mathcal P(q)\). It then computes the
\(\alpha\)-only and \(\beta\)-only total of every piece and prepares the
corresponding piece samplers. Only after all these totals are known does the
sampling phase begin. The following cases specify what setup records for each
piece and how the sampling phase later uses that record.

\myitems{
    \item For a canonical piece \(\S_w\),
    Lemma~\ref{lmm:global-key-range} identifies its intervals with the search-key
    range \(\I_w\) in both global samplers. During setup, a range-sum query
    on the \(\alpha\)-weighted sampler gives
    \(\operatorname{W}_{\alpha}(\S_w)\). The corresponding query on the
    \(\beta(I)\cdot|I|\)-weighted sampler gives
    \(\operatorname{W}_{\beta}(\S_w,q)\), because the query-containment
    property gives \(|I\cap q|=|I|\) for every \(I\in\S_w\). During
    sampling, a range sample over the recorded range in the appropriate
    global sampler provides the piece draw.

    \item For the \(\alpha\)-only weight of a boundary piece at node
    \(v\), suppose first that \(q_r<c_v\). The piece consists of the
    intervals whose left endpoints are at most \(q_r\). During setup, a range sum over \(({-}\infty,q_r]\) of the left \(\alpha\)-endpoint sampler
    gives its total. When \(c_v<q_\ell\), we instead use
    \([q_\ell,{+}\infty)\) of the right \(\alpha\)-endpoint sampler. When
    \(q_\ell\le c_v\le q_r\), the piece is all of \(\sigma_v\), so either
    complete \(\alpha\)-endpoint sampler gives the total. During sampling, a
    range sample over the same recorded range provides the piece draw.

    \item For the \(\beta\)-only weight of a left one-sided boundary
    piece, if \(q\) meets no slab, the total is zero and the piece is omitted.
    Otherwise, setup locates the first and last slabs \(\Gamma_a\) and
    \(\Gamma_b\) met by \(q\). Their clipped contributions are
    \(|q\cap\Gamma_a|\cdot\beta_a\) and
    \(|q\cap\Gamma_b|\cdot\beta_b\); one range-sum query on the slab
    sampler, over the split points strictly between \(s_a\) and \(s_b\),
    gives the sum of \(|\Gamma_i|\cdot\beta_i\) over the fully
    covered middle slabs. If \(a=b\), there is only one clipped contribution;
    any end slab or middle run with zero contribution is omitted.
    During sampling, we first choose an end slab or the middle run in
    proportion to these recorded contributions. A choice of the middle run
    invokes a range sample on the slab sampler to select \(\Gamma_i\); an
    end-slab choice already determines \(\Gamma_i\). We then draw an interval
    from \(({-}\infty,s_i]\) of the left \(\beta\)-endpoint sampler, which
    holds exactly the intervals crossing \(\Gamma_i\). The right one-sided case is
    symmetric. For a straddling piece, setup splits \(q\) at \(c_v\) and adds
    the two one-sided totals; sampling first chooses a side in proportion to
    those totals and then applies its recorded one-sided draw.
}

At the end of setup, summing the piece totals gives
\(\operatorname{W}_{\alpha}(q)\) and
\(\operatorname{W}_{\beta}(q)\), and the positive-weight pieces of each
sampler form its top-level alias structure.

The sampling phase independently chooses the \(\alpha\)-only or
\(\beta\)-only sampler \(t\) times with
probabilities \(\operatorname{W}_{\alpha}(q)/\operatorname{W}(q)\) and
\(\operatorname{W}_{\beta}(q)/\operatorname{W}(q)\), forming a sequence of
sampler choices. It batches equal choices, and each selected sampler applies
the two-step framework: choose a piece with its alias structure and invoke
the corresponding piece draw above. The returned intervals replace the
associated occurrences in the sequence, one each.

The two search paths require \(O(\log n)\) time. Setup then handles
\(O(\log n)\) pieces, spending \(O(\log n)\) time on the range operations
for each piece. Its total time is therefore \(O(\log^2 n)\). Each output
performs a constant number of alias choices in \(O(1)\) time and a constant
number of dynamic range samples in \(O(\log n)\) time each. The complete
query takes \(O(\log^2 n+t\cdot\log n)\) time.

\extraspacing{\bf Correctness.}
We establish correctness through three claims.
\myitems{
    \item The maintained tree yields the correct piece decomposition.
    The insertion rule stores an interval at the highest visited node whose
    key it contains, deletion preserves the routing rules, and rebuilding
    constructs a valid interval tree. Refreshing the subtree extrema also
    keeps every maintained domain interval correct. Hence,
    Lemma~\ref{lmm:boundary_path_canonical_node} applies after every update:
    the pieces in \(\mathcal P(q)\) are disjoint and their union is
    \(\Ov(q)\).

    \item Every piece handler uses the correct item set and weights. For
    a canonical piece, Lemma~\ref{lmm:global-key-range} selects exactly
    \(\S_w\), and query containment changes the global weight
    \(\beta(I)\cdot|I|\) into the required weight
    \(\beta(I)\cdot|I\cap q|\). For an \(\alpha\)-boundary piece, the
    endpoint ranges are exactly the intervals that overlap \(q\). For a
    \(\beta\)-boundary piece, the maintained slab weights give the exact
    clipped and full-slab contributions. If \(\Gamma_i\) is chosen, its
    contribution factor \(|q\cap\Gamma_i|\cdot\beta_i\) and the conditional
    interval probability \(\beta(I)/\beta_i\) cancel \(\beta_i\); summing
    over the slabs crossed by \(I\) yields
    \(\beta(I)\cdot|I\cap q|\). This is the cancellation argument proved in
    Appendix~\ref{app:linear_overlap_details}. The side choice for a
    straddling piece combines its two one-sided distributions.

    \item The two-step framework and the final sampler mixture preserve
    these piece-level distributions. Choosing a piece by its total weight and
    then using its piece sampler gives the correct \(\alpha\)-only or
    \(\beta\)-only distribution over \(\Ov(q)\). Mixing the two samplers
    when both totals are positive therefore returns each \(I\in\Ov(q)\) with
    probability
        \[
    \frac{\operatorname{W}_{\alpha}(q)}{\operatorname{W}(q)}
    \frac{\alpha(I)}{\operatorname{W}_{\alpha}(q)}
    +
    \frac{\operatorname{W}_{\beta}(q)}{\operatorname{W}(q)}
    \frac{\beta(I)\cdot|I\cap q|}{\operatorname{W}_{\beta}(q)}
    =
    \frac{\operatorname{w}(I,q)}{\operatorname{W}(q)}.
    \]

    A sampler with zero total weight is simply omitted. At every batching
    level, the independent choices form a sequence, draws assigned to the
    same handler are evaluated together, and their outputs replace the
    corresponding occurrences one for one. Conditioned on all choice
    sequences, the range samplers use fresh random choices. Batching thus
    changes only the evaluation order and preserves the joint distribution of
    \(t\) independent draws.
}

\section{The \textsc{IT-Direct} Baseline}
\label{app:it-direct}
\label{sec:standard_irrs_sampler}

The two-step framework of
Section~\ref{sec:interval_tree_candidate_discovery} admits a direct
implementation, which we call \textsc{IT-Direct} and use as a baseline.
It builds an interval tree \(\T\) on \(\S\). At each node \(v\), it
prebuilds an alias sampler over \(\S_v\) with fixed item weights
\(\alpha(I)+\beta(I)\cdot|I|\) and stores their total.

Given a query \(q\) and a sample size \(t\), \textsc{IT-Direct}
runs Algorithm~\ref{alg:query_template} under the IOAS weight
\(\operatorname{w}(I,q)\). It computes the piece decomposition
\(\mathcal P(q)\) with \(\T\) and performs the piece setup as follows.
\myitems{
    \item {\em Canonical piece \(\S_v\).} By the query-containment
    property (Section~\ref{sec:query-decomposition}), every
    interval \(I \in \S_v\) satisfies \(|I\cap q|=|I|\), so
    its IOAS weight \(\operatorname{w}(I,q)\) equals the
    fixed weight \(\alpha(I)+\beta(I)\cdot|I|\). The stored
    total is therefore the piece's total weight, and the prebuilt
    alias structure serves as its piece sampler.

    \item {\em Boundary piece.} At a boundary-path node \(v\), the
    overlapping intervals form a prefix of \(L_v^\ell\) or \(L_v^r\).
    \textsc{IT-Direct} enumerates this prefix, evaluates the
    weight \(\operatorname{w}(I,q)\) of each interval, sums them
    into the piece's total weight, and builds a temporary alias
    structure as the piece sampler.
}

\extraspacing{\bf Analysis.}
Each interval appears in one alias structure per ancestor of its storing
node, hence in \(O(\log n)\) structures overall. The space is
\(O(n\log n)\). A boundary prefix can contain \(n\) intervals, all of
which must be enumerated to build its query-dependent alias structure.
Thus, a query can take \(O(n)\) time regardless of the sample size
\(t\). The samplers of
Sections~\ref{sec:fixed_weight_component} and~\ref{sec:overlap_component}
avoid both costs: they use \(O(n)\) space and set up each piece without
enumerating it.

\end{document}